\documentclass[11pt]{article}

\usepackage[margin=1in]{geometry}
\usepackage{times}
\usepackage[authoryear,round]{natbib}
\usepackage{amsmath,amssymb}
\usepackage{booktabs}
\usepackage{float}
\usepackage{caption}
\usepackage[colorlinks=true,allcolors=blue]{hyperref}

\usepackage{graphicx}

\usepackage{url}

\title{Fine-Tuning Deep-Learning Phase Pickers for Seismic Event Detection and Location in Industrial Settings}

\author{Chengping Chai$^{1,*}$ \thanks{Corresponding author: chaic@ornl.gov \newline This manuscript has been authored in part by UT-Battelle, LLC, under contract DE-AC05-00OR22725 with the US Department of Energy (DOE). The US government retains and the publisher, by accepting the article for publication, acknowledges that the US government retains a nonexclusive, paid-up, irrevocable, worldwide license to publish or reproduce the published form of this manuscript, or allow others to do so, for US government purposes. DOE will provide public access to these results of federally sponsored research in accordance with the DOE Public Access Plan (http://energy.gov/downloads/doe-public-access-plan).}, Qingkai Kong$^2$, Alex Dzubay$^3$, Avigyan Chatterjee$^2$,  \\ Josh C. Stachnik$^3$, Scott Fertig$^3$, Jeffrey Liefer$^3$, Paul Friberg$^3$, Monica Maceira$^1$ and Kayla A. Kroll$^2$ \\
$^1$ Oak Ridge National Laboratory, Oak Ridge, Tennessee 37830, USA \\
$^2$ Lawrence Livermore National Laboratory, Livermore, California 94550, USA \\
$^3$ Instrumental Software Technologies, Inc., Saratoga Springs, New York 12866, USA}

\begin{document}

\maketitle

\begin{abstract}

Industrial seismic waveforms can differ from those represented in public training datasets, potentially limiting the performance of pretrained phase pickers. We evaluated SEMISI (Seismic Event Monitoring Integrated with Super Intelligence), an integrated phase-picking and event-location workflow, on four industrial test datasets (7,530--22,716 event waveforms each) from Instrumental Software Technologies, Inc. (ISTI). We trained a PhaseNet-architecture model, SWPicker (Seismic Wave Picker), on MERGED, a combination of four public datasets and 43,871 analyst-picked ISTI training waveforms, and then further fine-tuned it on the ISTI waveforms to obtain SWPicker TL. For comparison, we used the original PhaseNet, an ISTI-fine-tuned PhaseNet, PhaseNO, and ISTI analyst picks. All pick sets were processed through the same sequence: PyOcto association, Hypoinverse initial location, and HypoDD relative relocation. Fine-tuning increased relocated-event yield relative to SWPicker in all four tests, and SWPicker TL produced the largest deep-learning-derived catalog in three tests (PhaseNO in Test 2). The ISTI pick-derived reference catalog was larger in Tests 1 and 4. Relative to that reference, SWPicker TL had recall of 87--94\% in Tests 1--3 and the highest F1 in Tests 1, 3 and 4, but with lower precision than SWPicker. F1 values of SWPicker TL, PhaseNet TL and PhaseNO were within 0.2 percentage points in Test 2, and those of SWPicker TL and PhaseNet TL within 0.3 points in Test 3. Agreement was much lower in Test 4 for all pickers (F1 $\leq$ 53.5\%). SWPicker TL had the lowest median HypoDD root-mean-square residual among the deep-learning-derived catalogs in all four tests. Estimated magnitudes of completeness did not show a consistent reduction relative to the ISTI reference. Additional fine-tuning on industrial waveforms can increase workflow yield and reference-catalog agreement; independent event and location validation is needed to assess completeness and absolute location accuracy.

\end{abstract}

\par

\section{Introduction}

Seismic monitoring supports safety and operational decisions in subsurface industries, including mining, geothermal energy, oil and gas production, and underground fluid injection. Activities such as injection, extraction, mining, and hydraulic fracturing can alter subsurface stresses and induce earthquakes, some of which may be damaging \citep{ellsworth2013injection,keranen2014oklahoma}. Traffic-light protocols link seismic thresholds to operational responses, while forecasts can inform decisions about changing activity \citep{mignan2017trafficlight,kiralyproag2016forecast}. Seismic observations also help track fracture growth and fluid migration and characterize reservoir structure and fault networks \citep{zang2017fracture,chai2020transfer}. Monitoring records can support regulatory compliance and document risk-management decisions where required \citep{usepa2015disposal,zhou2024geothermal}. These applications depend on reliable event detection and consistent locations, particularly for small-magnitude seismicity.\par

Deep-learning phase pickers are widely used to build earthquake catalogs \citep{zhu2019phasenet,mousavi2020earthquake}, but they are usually trained on recordings of tectonic earthquakes. Industrial waveforms can differ from these training data in source--receiver distance, magnitude, noise, and recording characteristics. In the ISTI data used here, for example, the median S--P time is approximately 1~s, compared with approximately 4--5~s for the public datasets (Section~2). Previous studies have adapted pretrained seismic phase pickers to settings with limited labeled data, including hydraulic-fracturing microseismic data and a volcano-monitoring deployment \citep{chai2020transfer,lapins2021transfer}. These studies show that transfer learning can reduce the amount of target-domain data needed relative to training a model from scratch. However, an adapted picker may retain systematic errors from pretraining, such as missed or false picks when industrial waveforms differ in noise or recording characteristics. Fine-tuning on a small dataset may also cause the model to fit the stations and noise conditions represented in that dataset, reducing its accuracy at new sites or under different operating conditions.\par

Public waveform datasets such as STEAD, INSTANCE, TXED, and CEED provide diverse examples for training deep-learning phase pickers \citep{mousavi2019stead,michelini2021instance,chen2024txed,zhu2025ceed,woollam2022seisbench}, but performance can vary across networks and recording conditions. Using the same four ISTI test datasets considered here, \citet{kong2026phaseno} compared PhaseNO \citep{sun2023phaseno}, PhaseNet \citep{zhu2019phasenet}, and EQTransformer \citep{mousavi2020earthquake}. PhaseNO generally produced more picks and higher recall, whereas PhaseNet achieved higher pick precision; PhaseNO also achieved higher event-association F1 scores in three of the four tests. Pick-level and association-level scores do not, however, show how a picker affects the final catalog, because event yield, locations, and residuals also depend on the subsequent location and relocation steps.\par

Here we extend that comparison to the full detection-and-location workflow. We evaluate pickers within SEMISI (Seismic Event Monitoring Integrated with Super Intelligence), in which picks are associated with PyOcto \citep{munchmeyer2024pyocto}, initially located with Hypoinverse \citep{klein2002hypoinverse}, and relatively relocated with HypoDD \citep{waldhauser2000hypodd}. We trained SWPicker on combined public and ISTI data, fine-tuned it on ISTI TRAIN to obtain SWPicker TL, and compared it with PhaseNet, an ISTI-fine-tuned PhaseNet, and PhaseNO. ISTI analyst picks were processed through the same sequence to provide a common reference rather than an independent benchmark of absolute locations. We address three questions. (1) Does additional fine-tuning on industrial waveforms increase event yield and agreement with the reference catalog? (2) How do the pickers differ in relative locations and differential travel-time residuals? (3) Do they change estimates of the magnitude of completeness? We also report an example workflow runtime.\par

\section{Data}

We pretrained the phase pickers on public benchmark datasets and proprietary ISTI data, then fine-tuned them on ISTI data alone. The full workflow was also evaluated on ISTI data.

\subsection{Public benchmark datasets}

The public data comprised labeled earthquake waveforms from STEAD \citep{mousavi2019stead} (global), INSTANCE \citep{michelini2021instance} (Italy), TXED \citep{chen2024txed} (Texas), and CEED \citep{zhu2025ceed} (California), together with noise-only traces from STEAD, INSTANCE, and TXED. Table~\ref{tab:benchmark-datasets} summarizes dataset sizes and source--receiver distances; Figure~\ref{fig:main-1} shows the event and station distributions. To retain both arrivals within the 30-s model input window, we selected earthquake waveforms with S--P times shorter than 20~s. The datasets have distinct S--P-time distributions (Figure~\ref{fig:main-2}a--d), and combining them broadens the range of S--P times covered. All waveforms were sampled at 100~Hz and band-pass filtered between 1 and 45~Hz, consistent with previously published models \citep{zhu2019phasenet,mousavi2020earthquake}.\par

\begin{table*}
\centering
\footnotesize
\setlength{\tabcolsep}{5pt}
\caption{Summary of public benchmark dataset sizes, retained earthquake waveforms after applying the S--P $<$ 20~s filter, noise-only traces, and source--receiver distance statistics. Source earthquake and noise counts are those reported for the original datasets.}
\label{tab:benchmark-datasets}
\begin{tabular}{lrrrrr}
\hline
Dataset & \shortstack{Source event\\waveforms} & \shortstack{Retained 3C\\waveforms} & \shortstack{Noise-only\\traces} & \shortstack{Median distance\\(km)} & \shortstack{Maximum distance\\(km)} \\
\hline
STEAD \citep{mousavi2019stead} & $>$1,030,000 & 993,421 & $>$235,000 & 39 & 346 \\
INSTANCE \citep{michelini2021instance} & $>$1,159,000 & 641,793 & 132,000 & 47 & 683 \\
TXED \citep{chen2024txed} & $>$312,000 & 213,227 & 207,000 & 51 & 714 \\
CEED \citep{zhu2025ceed} & $>$4,140,000 & 4,132,282 & Not reported & 33 & 719 \\
\hline
\end{tabular}
\end{table*}

\par

\subsection{ISTI industrial-site data}

\begin{figure*}

\centering

\includegraphics[width=\textwidth]{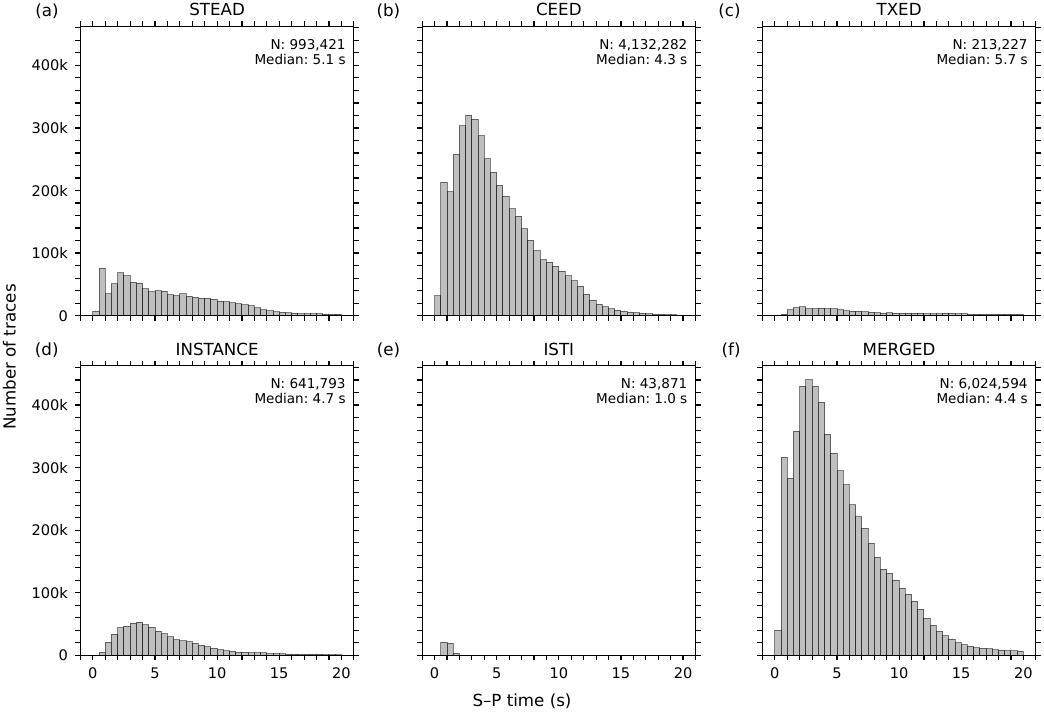}

\caption{Distribution of S--P times for each individual dataset and the MERGED dataset, shown with a shared y-axis. S--P time is calculated as the S-wave arrival time minus the P-wave arrival time. $N$ denotes the total number of seismic records; the labeled central value is the median S--P time. An alternative with an independent y-axis scale for each panel is provided in Figure A1.}

\label{fig:main-2}

\end{figure*}

The proprietary ISTI data comprised a training dataset and four test datasets. The four test sites are entirely separate from the sites in the training data, so the evaluation measures performance at sites not seen during training or fine-tuning. All records were 120-s, three-component waveforms, which we resampled to 100~Hz and band-pass filtered between 1 and 45~Hz, as for the public data. The initial training dataset contained 76,505 event waveforms from 7,363 unique events and 75,358 noise-only traces. We selected the 43,871 event waveforms with both analyst-reviewed P- and S-wave picks as ISTI TRAIN and discarded the remaining 32,634 event waveforms. Its median S--P time is approximately 1~s, compared with approximately 4--5~s for the public datasets (Figure~\ref{fig:main-2}e), reflecting the short source--receiver distances typical of local industrial monitoring networks.\par

Table~\ref{tab:isti-tests} summarizes the four test datasets (ISTI Test 1--4), which contain between 7,530 and 22,716 event waveforms recorded by 8 to 12 stations. Median S--P times for the test datasets (0.75--0.94~s) are similar to that of ISTI TRAIN, and median nearest-station spacings are 1.1--1.8~km. Their reference catalogs consist mainly of shallow, low-magnitude events \citep{kong2026phaseno}. ISTI provided analyst-reviewed P- and S-wave arrival times and relative event and station locations; absolute coordinates were withheld for confidentiality. The cataloged events in Table~\ref{tab:isti-tests} were provided by ISTI and produced with the ISTI workflow. In this study, the analyst picks for each test dataset were instead processed through the same association and location sequence as the deep-learning picks to form the reference catalogs used in Section~\ref{sec:results}, so the event counts of those catalogs can differ from the ISTI catalog counts.\par

\begin{table*}
\centering
\scriptsize
\setlength{\tabcolsep}{4pt}
\caption{Summary of the four proprietary ISTI test datasets. Cataloged events are those provided by ISTI. Event waveforms are three-component station recordings of the cataloged events. Median S--P times are for event--station pairs with both analyst P and S picks; median hypocentral distances use all event--station pairs. Nearest-station spacing is the median over stations of the distance to the closest other station. Because absolute coordinates were withheld, distances were computed from the relative coordinates provided by ISTI using an arbitrary reference latitude and longitude, and are therefore approximate. Relative magnitude characteristics are based on the distributions reported by \citet{kong2026phaseno}.}
\label{tab:isti-tests}
\begin{tabular}{lrrrrrrl}
\hline
Dataset & \shortstack{Cataloged\\events} & \shortstack{Event\\waveforms} & Stations & \shortstack{Median S--P\\(s)} & \shortstack{Median hypo.\\distance (km)} & \shortstack{Median nearest-\\station spacing (km)} & \shortstack{Relative magnitude\\characteristics} \\
\hline
ISTI Test 1 & 635 & 7,620 & 12 & 0.94 & 4.3 & 1.6 & Smaller than Tests 2 and 3 \\
ISTI Test 2 & 1,339 & 12,048 & 9 & 0.83 & 3.5 & 1.1 & Larger than Tests 1 and 4 \\
ISTI Test 3 & 1,893 & 22,716 & 12 & 0.86 & 4.2 & 1.1 & Larger than Tests 1 and 4 \\
ISTI Test 4 & 943 & 7,530 & 8 & 0.75 & 3.3 & 1.8 & Smaller than Tests 2 and 3 \\
\hline
\end{tabular}
\end{table*}

\par

\subsection{Combined training dataset}

We combined the retained public event waveforms and ISTI TRAIN into MERGED, which contains 6,024,594 three-component earthquake waveforms: 68.6\% from CEED, 16.5\% from STEAD, 10.7\% from INSTANCE, 3.5\% from TXED, and 0.7\% from ISTI TRAIN. MERGED also includes more than 649,000 noise-only traces from the public datasets and ISTI. We used MERGED for pretraining and ISTI TRAIN for subsequent fine-tuning.\par

\begin{figure*}

\centering

\includegraphics[width=\textwidth]{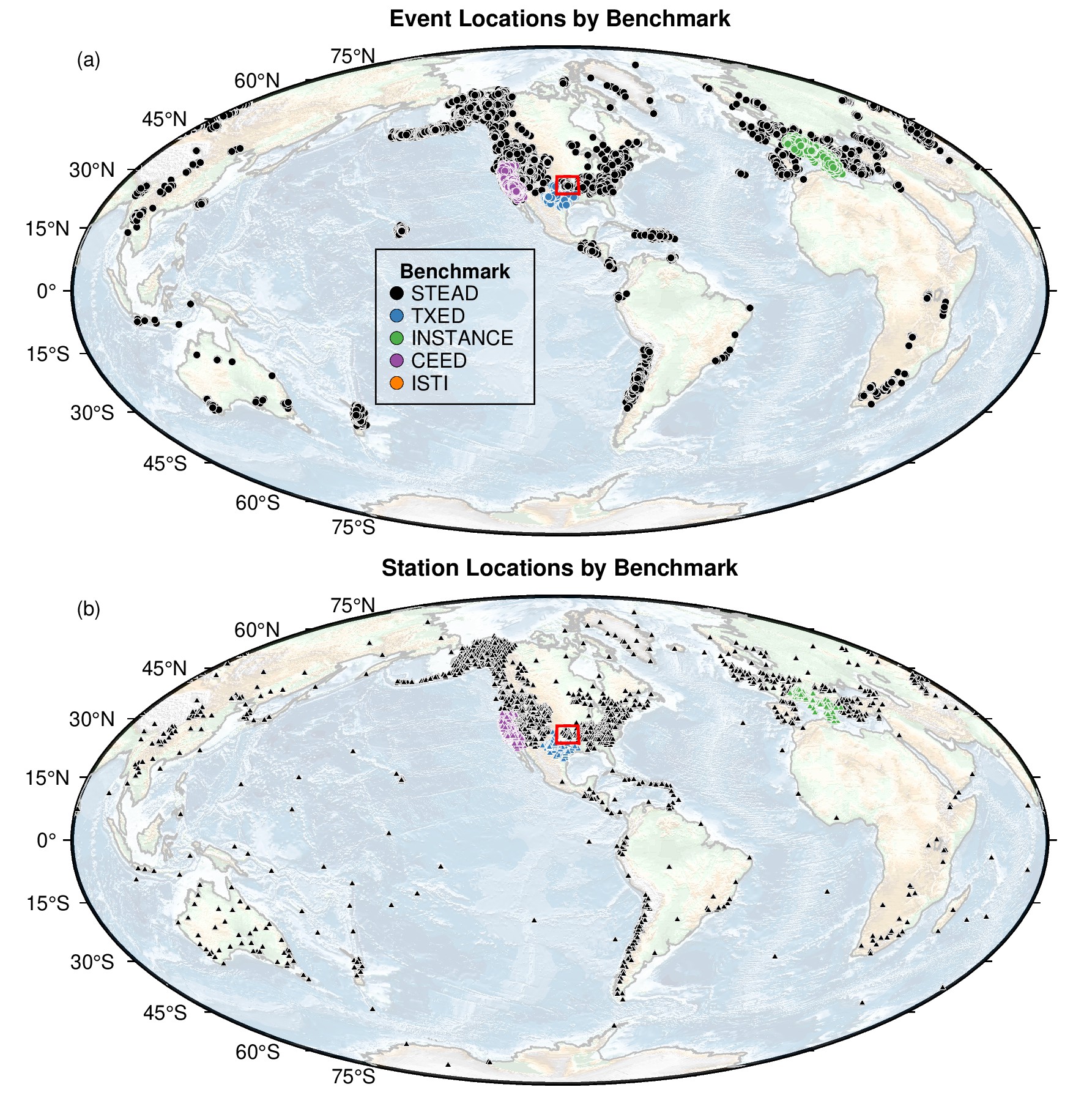}

\caption{Spatial distribution of seismic stations and events in the open benchmark datasets STEAD, TXED, INSTANCE, and CEED. Events and stations located within the red box were excluded from deep-learning model training. ISTI data locations are not shown because of data privacy restrictions.}

\label{fig:main-1}

\end{figure*}

\section{Methodology}

\begin{figure*}

\centering

\includegraphics[width=\textwidth]{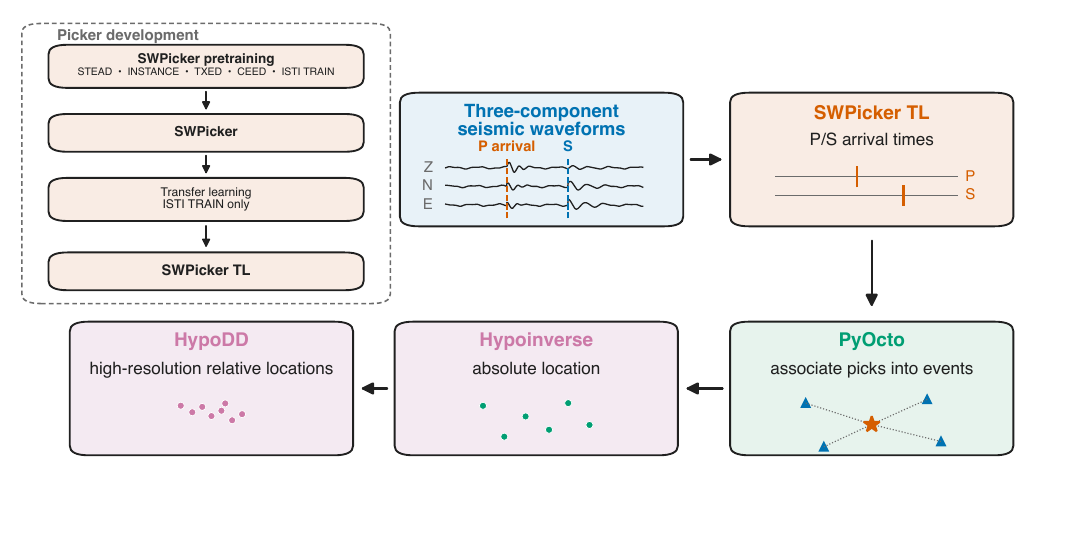}

\caption{Overview of the SEMISI workflow, which comprises a phase-picker development component and a seismic-event monitoring component.}

\label{fig:main-3}

\end{figure*}

We developed SEMISI, a workflow for detecting and locating seismic events at industrial sites. As illustrated in Figure~\ref{fig:main-3}, SEMISI has two stages: (1) developing and training a seismic phase picker and (2) applying the trained picker within an association, location, and relocation sequence to detect and locate seismic events. The second stage was inspired by QuakeFlow \citep{zhu2023quakeflow}.\par

\subsection{Phase-picker pretraining}

We first pretrained a deep-learning model from scratch on the MERGED dataset, following the training strategy of \citet{chai2025pickerxl}. The model architecture followed the SeisBench implementation \citep{woollam2022seisbench} of PhaseNet \citep{zhu2019phasenet}. Its input consisted of record-wise amplitude-normalized, three-component seismograms, and its output consisted of time-dependent probabilities for P-wave arrivals, S-wave arrivals, and noise. Both the inputs and the target distributions were 30~s long and sampled at 100~Hz, consistent with the PhaseNet configuration. We generated the target P- and S-wave probability distributions by centering truncated Gaussian functions with a width of 0.02~s at the corresponding manually assigned arrival times. The target noise probability at each time sample was defined as \(q_N(t)=1-q_P(t)-q_S(t)\), where \(q_P(t)\) and \(q_S(t)\) denote the target P- and S-wave probabilities.\par

We reserved a geographic holdout for future evaluation of model generalization; results for this holdout are not reported here. We selected Oklahoma because it has substantial seismic activity, which provides enough records for evaluation, and because it was not used to train the original PhaseNet model. We therefore excluded events and stations within the Oklahoma region (red box in Figure~\ref{fig:main-1}) before splitting MERGED, which kept Oklahoma records out of the training and validation sets. The remaining MERGED waveforms were randomly split into training and validation sets comprising 95\% and 5\% of the data, respectively. We trained the model using the Adam optimizer with a learning rate of 10$^{-6}$, a batch size of 64, and 50 epochs. We call the resulting model the Seismic Wave Picker (SWPicker) to distinguish the model weights trained in this study from the original PhaseNet weights; SWPicker uses the PhaseNet architecture rather than a new network architecture.\par

\subsection{Fine-tuning on ISTI data}

We then fine-tuned SWPicker using the same 43,871 ISTI TRAIN waveforms, which were also included in the MERGED pretraining set and constituted 0.7\% of its event waveforms. This transfer-learning step adapted SWPicker to industrial-site monitoring. We prepared the input--target pairs using the same procedure as for pretraining and kept the batch size of 64 and 50 epochs, but reduced the learning rate to 10$^{-7}$. We refer to the resulting transfer-learned model as SWPicker TL.\par

\subsection{Comparison pick sets}

We compared SWPicker TL with five other pick sets: the pretrained SWPicker, the original PhaseNet model implemented in SeisBench, a PhaseNet model fine-tuned on the ISTI TRAIN dataset (PhaseNet TL), PhaseNO \citep{sun2023phaseno}, and the arrival-time picks provided by ISTI (hereafter ``Catalog Picks''). The P- and S-pick probability thresholds for both SWPicker and SWPicker TL were 0.1. For SeisBench PhaseNet, we used the pretrained ``original'' model and the \texttt{classify} method without explicitly passing pick thresholds. The P- and S-pick thresholds were the SeisBench class defaults of 0.3. PhaseNet TL and PhaseNO also used a pick threshold of 0.3 for both P and S waves. PhaseNO directly processes waveforms from multiple seismic stations, whereas the other deep-learning models use waveforms from individual stations as input. The PhaseNO phase picks were taken from \citet{kong2026phaseno}; we processed them through the same PyOcto--Hypoinverse--HypoDD workflow as the other pick sets.\par

\subsection{Event association, location, and relocation}

Each pick set was passed through the same sequence. PyOcto associated the picks into events \citep{munchmeyer2024pyocto}. Initial event locations were then estimated using Hypoinverse \citep{klein2002hypoinverse}, followed by HypoDD \citep{waldhauser2000hypodd} to refine relative event locations.\par

PyOcto association used the one-dimensional velocity model described by \citet{kong2026phaseno}. The PyOcto travel-time grid spacing was 0.01~km, with horizontal and vertical extents of 20~km, a 60-s time-before window, and a minimum of five picks per event; no minimum P- or S-pick count was imposed. The association volume spanned 0--20~km depth. \par

Hypoinverse locations were calculated with a five-station minimum and an 8-km trial depth, using the same one-dimensional velocity model \citep{kong2026phaseno}. Events were retained for subsequent relocation when their normalized RMS residual was at most 0.5, station azimuthal gap was at most 350$^\circ$, depth was at most 30~km, and estimated vertical and horizontal location errors were at most 15 and 10~km, respectively. For each retained event, only P- and S-wave picks with absolute travel-time residuals no greater than three times the event RMS were passed to HypoDD. HypoDD used catalog P- and S-phase data, a maximum event-cluster centroid-to-station distance of 120~km, and a minimum of eight shared catalog observations to link event pairs. Relocation used network starting locations and the least-squares QR (LSQR) algorithm \citep{paige1982lsqr}. HypoDD used the same one-dimensional velocity model \citep{kong2026phaseno}.\par

\subsection{Reference catalog and evaluation metrics}

Because absolute ISTI event coordinates were unavailable and Hypoinverse and HypoDD perform their calculations in a local Cartesian coordinate system, we could not directly compare the resulting locations with the ISTI locations. We therefore processed the ISTI Catalog Picks through the same PyOcto--Hypoinverse--HypoDD workflow to generate a reference catalog in the same local coordinate frame as the model-derived catalogs. This pick-derived catalog provides a consistent within-workflow benchmark for comparing event counts, matched events, relative locations, and HypoDD residuals; it is not an independent ground-truth catalog of absolute locations. The number of events relocated by HypoDD measures workflow yield, while the HypoDD root-mean-square (RMS) travel-time residual summarizes the fit of relocated events to differential travel-time observations. The event-matching and magnitude-of-completeness analyses are described with the results in Section~\ref{sec:results}.\par

\subsection{Computational timing}

A single end-to-end timing run for Test 1 using SWPicker TL took 289~s on a Linux host with 64 logical CPUs; model inference ran on the CPU. The timer included model loading, picking, association, and location. No other model--test combinations were timed, so this is a workflow timing example rather than a cross-model speed comparison.\par

\section{Results}
\label{sec:results}

\subsection{Phase-pick agreement with ISTI Catalog Picks}

\begin{figure*}

\centering

\includegraphics[width=\textwidth,height=0.8\textheight,keepaspectratio]{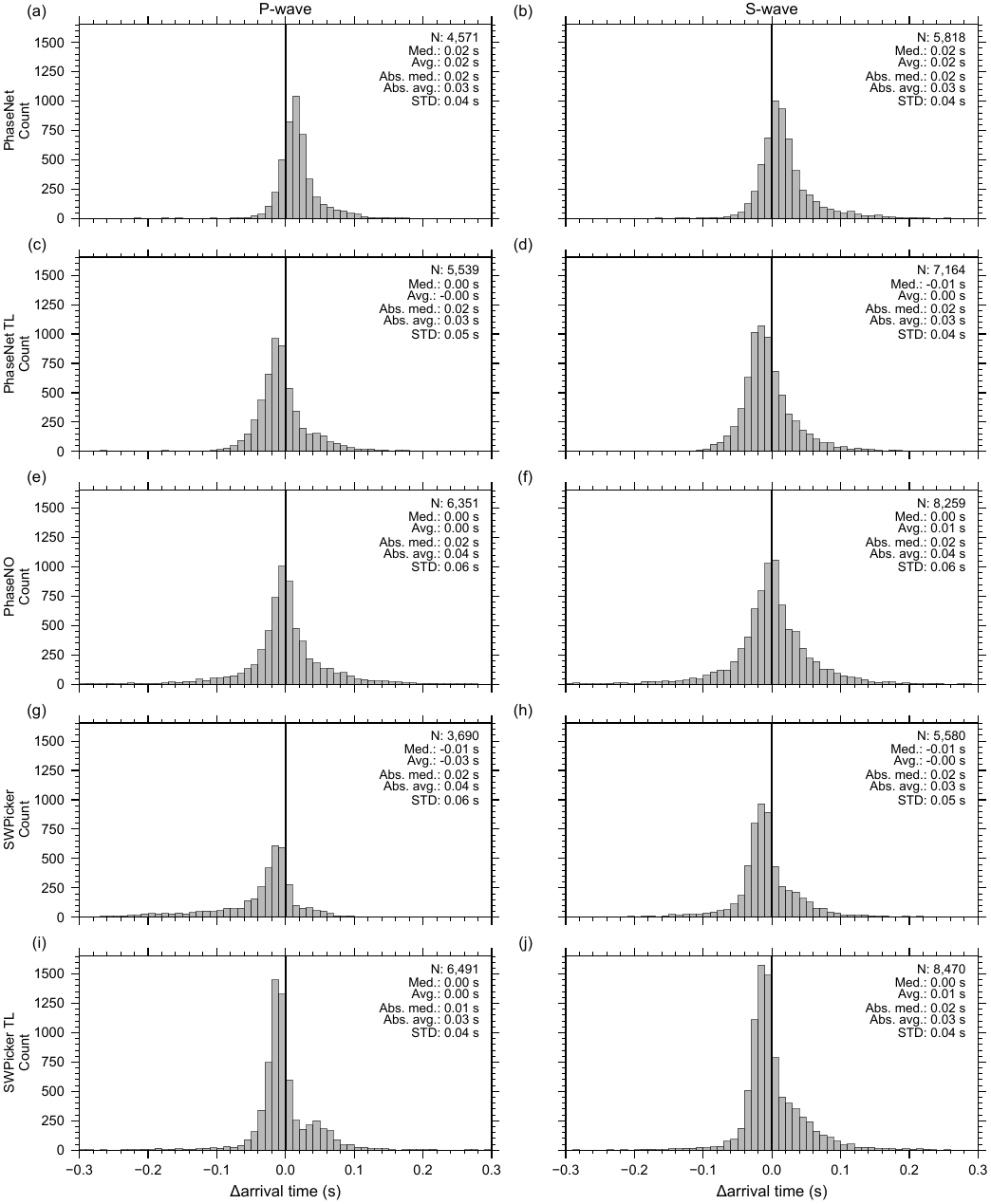}

\caption{Comparison of P-wave (left column) and S-wave (right column) arrival-time differences between picks derived by deep-learning models (PhaseNO, PhaseNet, PhaseNet TL, SWPicker, SWPicker TL) and ISTI Catalog Picks for the ISTI Test 1 dataset. Differences are model minus ISTI, for picks matched one-to-one within 0.3~s by source waveform, station, and phase. N denotes the total number of matched arrival-time picks; Med., the median arrival-time difference; Avg., the mean arrival-time difference; Abs. med., the median absolute arrival-time difference; Abs. avg., the mean absolute arrival-time difference; and STD, the standard deviation.}

\label{fig:main-4}

\end{figure*}

Training of both SWPicker and SWPicker TL converged successfully, with similar training and validation loss curves (Figure A2). We first compared P- and S-wave arrival times from each deep-learning pick set with the ISTI Catalog Picks. Picks were matched one-to-one to ISTI picks from the same source waveform, station, and phase, and a model pick had to fall within 0.3~s of the ISTI pick to be included; this prevents unrelated false picks from being counted as very large timing errors. The number of matched arrivals therefore reflects both how many picks a model produced and how well they agree with the catalog picks, and the timing statistics describe matched picks only. For ISTI Test 1, SWPicker TL produced the greatest number of matched P- and S-wave picks (6,491 and 8,470), followed by PhaseNO (6,351 and 8,259), PhaseNet TL (5,539 and 7,164), PhaseNet (4,571 and 5,818), and SWPicker (3,690 and 5,580) (Figure~\ref{fig:main-4}). The median absolute arrival-time difference was 0.01--0.02~s for all models, and the standard deviations were 0.04--0.06~s. SWPicker TL had a standard deviation of 0.04~s for both phases, whereas PhaseNO had the largest (0.06~s). For ISTI Test 2, PhaseNO produced slightly more matched picks than SWPicker TL, whereas the other deep-learning models produced fewer P- and S-wave picks than SWPicker TL (Figure A3). SWPicker TL generated the largest number of matched P- and S-wave picks among all models for both the ISTI Test 3 and Test 4 datasets (Figures A4--A5).\par

\subsection{Relocated-event yield}

Table~\ref{tab:hypodd-counts} summarizes the total number of relocated events and the number within each test's depth-profile corridor. The catalogs were generated independently, so the counts do not imply that they contain identical events; event-level overlap is assessed in Section~\ref{sec:agreement}.\par

\begin{figure*}

\centering

\includegraphics[width=\textwidth]{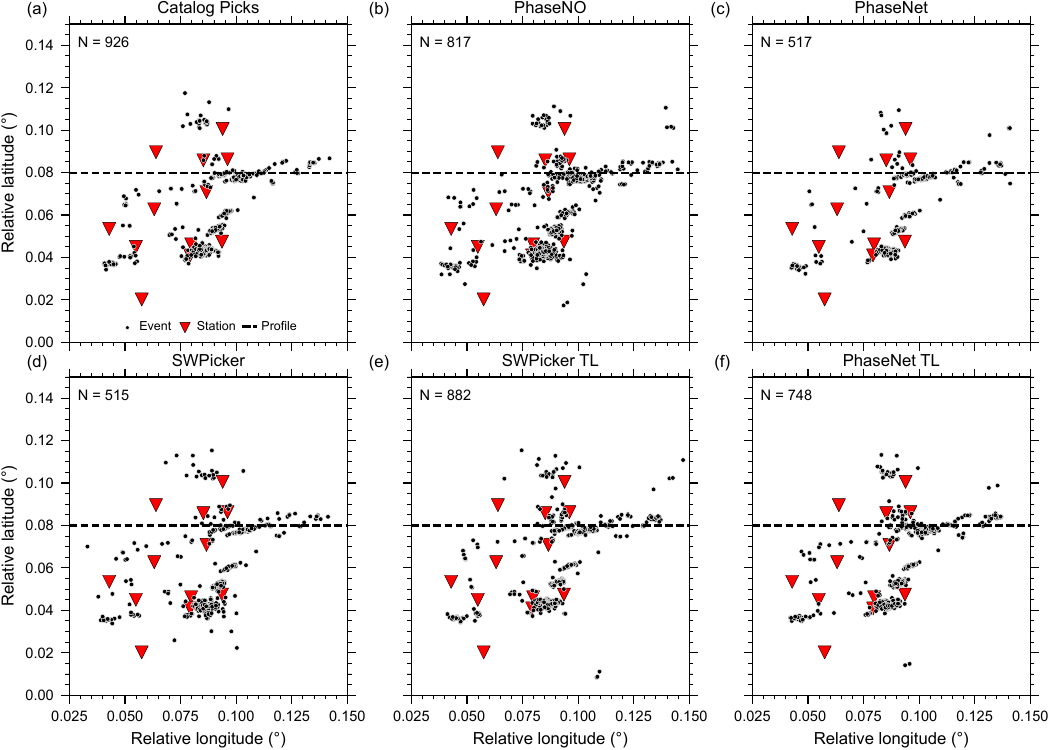}

\caption{Map-view comparison of HypoDD-derived event locations obtained using ISTI Catalog Picks and picks from five deep-learning models (PhaseNO, PhaseNet, PhaseNet TL, SWPicker, SWPicker TL) for the ISTI Test 1 dataset. TL stands for transfer learning. $N$ denotes the total number of events relocated by HypoDD. The dashed line indicates the depth profile shown in Figure~\ref{fig:main-6}.}

\label{fig:main-5}

\end{figure*}

\begin{figure*}

\centering

\includegraphics[width=\textwidth]{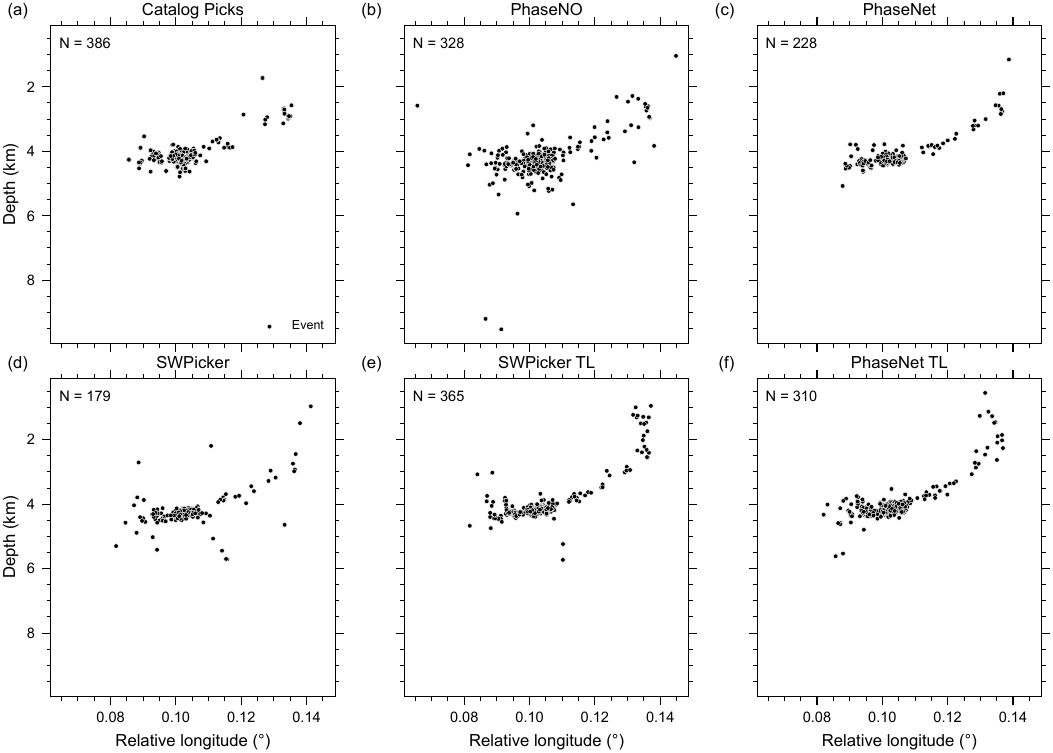}

\caption{Depth-profile comparison of HypoDD-derived event locations obtained from ISTI Catalog Picks and picks generated by five deep-learning models (PhaseNO, PhaseNet, PhaseNet TL, SWPicker, SWPicker TL) for the ISTI Test 1 dataset. TL denotes transfer learning. $N$ denotes the total number of seismic events located within 0.005$^\circ$ horizontal distance of the profile.}

\label{fig:main-6}

\end{figure*}

For ISTI Test 1, the HypoDD earthquake catalogs derived from the five deep-learning pick sets show general agreement with the catalog derived from ISTI Catalog Picks, although the relocated event distributions differ among pick sets (Figure~\ref{fig:main-5}). ISTI Catalog Picks yielded the most relocated events in Test 1 (926), followed by SWPicker TL (882) and PhaseNO (817). This measures workflow yield; it is not evidence that the reference catalog is complete or that every listed event is real, and the comparison does not establish why the yield was higher. The Test 1 profile follows relative latitude 0.08$^\circ$ and shows the event-depth distribution within 0.005$^\circ$ horizontally of the section (Figure~\ref{fig:main-6}). The profile provides a spatial comparison of event concentration and geometry; its event count alone does not measure location accuracy. Waveform panels for ten of the Test 1 additional-event candidates, selected at roughly every seventh candidate in event-identifier order, are provided in the appendix (Figures A6--A15) for qualitative inspection; they do not constitute independent analyst validation of each event.\par

\begin{table*}
\centering
\scriptsize
\setlength{\tabcolsep}{3pt}
\caption{Number of HypoDD-relocated catalog rows in each test and number within the corresponding depth-profile corridor. Profile counts include events within 0.005$^\circ$ horizontally of the profile. Profile relative latitudes are 0.080$^\circ$ for Test 1, 0.065$^\circ$ for Test 2, 0.080$^\circ$ for Test 3, and 0.090$^\circ$ for Test 4. The Test 1 ISTI Catalog Picks total includes two rows without valid map coordinates; these rows are excluded from the map and event-matching analyses. Catalogs were independently generated, so counts do not indicate event-by-event matches. Boldface marks the largest count among the deep-learning methods in each test and metric; ISTI Catalog Picks is the reference and is not highlighted.}
\label{tab:hypodd-counts}
\begin{tabular}{lrrrrrrrr}
\hline
& \multicolumn{2}{c}{Test 1} & \multicolumn{2}{c}{Test 2} & \multicolumn{2}{c}{Test 3} & \multicolumn{2}{c}{Test 4} \\
Method & Relocated & Profile & Relocated & Profile & Relocated & Profile & Relocated & Profile \\
\hline
Catalog Picks & 926 & 386 & 1,899 & 1,402 & 3,795 & 3,430 & 1,218 & 265 \\
PhaseNO & 817 & 328 & \textbf{2,006} & 1,364 & 3,860 & 3,051 & 1,010 & \textbf{220} \\
PhaseNet & 517 & 228 & 1,610 & 1,191 & 2,625 & 2,462 & 351 & 36 \\
PhaseNet TL & 748 & 310 & 1,955 & 1,355 & 3,501 & 3,165 & 874 & 168 \\
SWPicker & 515 & 179 & 1,325 & 828 & 1,915 & 1,536 & 578 & 99 \\
SWPicker TL & \textbf{882} & \textbf{365} & 1,965 & \textbf{1,519} & \textbf{4,093} & \textbf{3,665} & \textbf{1,083} & 201 \\
\hline
\end{tabular}
\end{table*}

\begin{figure*}

\centering

\includegraphics[width=\textwidth]{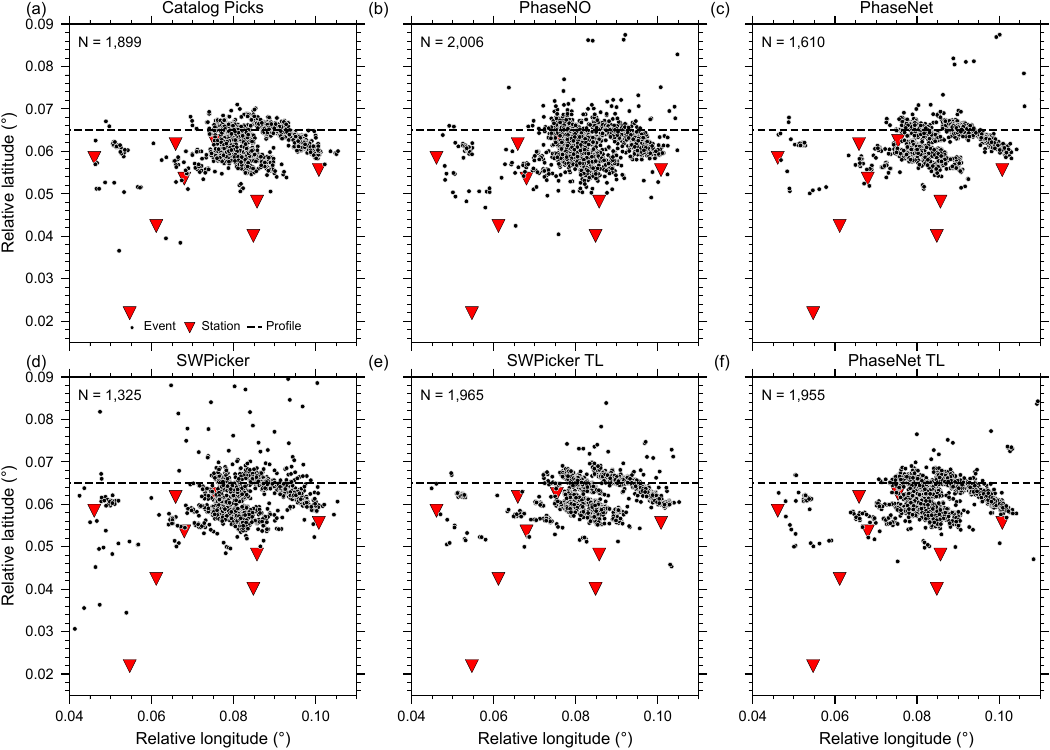}

\caption{Same as Figure~\ref{fig:main-5} but for the ISTI Test 2 dataset.}

\label{fig:main-7}

\end{figure*}

\begin{figure*}

\centering

\includegraphics[width=\textwidth]{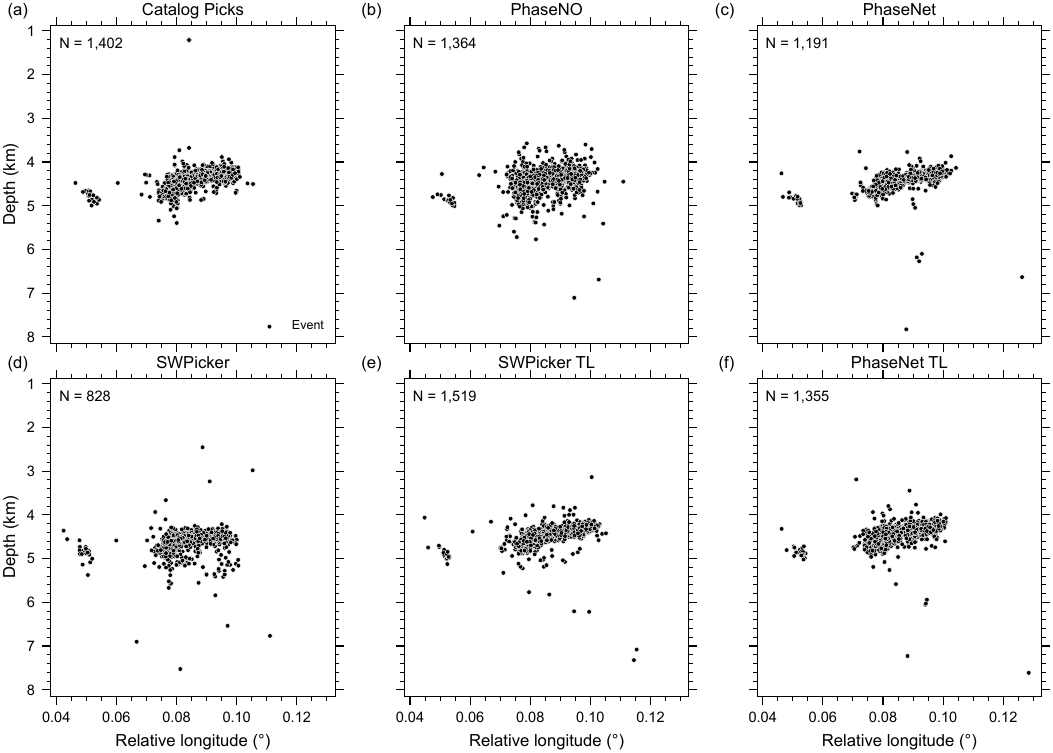}

\caption{Same as Figure~\ref{fig:main-6}, but for the ISTI Test 2 dataset.}

\label{fig:main-8}

\end{figure*}

For ISTI Test 2, PhaseNO, SWPicker TL, and PhaseNet TL yielded more relocated events than ISTI Catalog Picks (Figure~\ref{fig:main-7}; Table~\ref{tab:hypodd-counts}). The Test 2 depth profile follows relative latitude 0.065$^\circ$ (Figure~\ref{fig:main-8}) and compares the depth distribution and concentration of events along the same section; the corresponding profile counts are reported in Table~\ref{tab:hypodd-counts}.\par

For ISTI Test 3, SWPicker TL and PhaseNO yielded more relocated events than ISTI Catalog Picks, with SWPicker TL producing the largest catalog (Figure A16; Table~\ref{tab:hypodd-counts}). The depth profile at relative latitude 0.08$^\circ$ compares the depth distribution of events along the section; SWPicker TL also had the largest number of events within the 0.005$^\circ$ corridor (Figure A17; Table~\ref{tab:hypodd-counts}).\par

For ISTI Test 4, ISTI Catalog Picks yielded the largest relocated catalog, while SWPicker TL yielded the most events among the deep-learning models (Figure A18; Table~\ref{tab:hypodd-counts}). The profile at relative latitude 0.09$^\circ$ shows the depth distribution along the section; ISTI Catalog Picks had the largest event count within its 0.005$^\circ$ corridor (Figure A19; Table~\ref{tab:hypodd-counts}).\par

\subsection{Event-level agreement with the reference catalog}
\label{sec:agreement}

We assessed event-level catalog agreement by pairing events derived from the same source waveform with the nearest corrected origin time within 5~s. A matched pair is a true positive (TP); unmatched model events are false positives (FP), and unmatched reference events are false negatives (FN). Precision is TP/(TP+FP), recall is TP/(TP+FN), and F1 is their harmonic mean. Table~\ref{tab:event-level-metrics} reports these metrics for each picker and test. These are reference-relative agreement scores: the ISTI Catalog Picks processed through the same workflow provide a comparison reference rather than independent ground truth. Origin-time proximity alone can also pair distinct events, particularly during closely spaced sequences.\par

SWPicker TL had the highest F1 in Tests 1, 3, and 4, and PhaseNet TL had the highest F1 in Test 2 (Table~\ref{tab:event-level-metrics}). The margins in Tests 2 and 3 are small: in Test 2, F1 was 92.4\%, 92.3\%, and 92.2\% for PhaseNet TL, SWPicker TL, and PhaseNO, respectively, and in Test 3 SWPicker TL (84.6\%) exceeded PhaseNet TL (84.3\%) by 0.3 percentage points. Fine-tuning raised recall at the expense of precision. In Test 1, for example, recall increased from 52.7\% for SWPicker to 87.0\% for SWPicker TL while precision decreased from 94.8\% to 91.4\%. SWPicker had the highest precision in every test. Agreement was much lower in Test 4 for all pickers: F1 was at most 53.5\%, precision at most 80.8\%, and recall at most 50.5\%.\par

\begin{figure*}

\centering

\includegraphics[width=\textwidth,height=0.8\textheight,keepaspectratio]{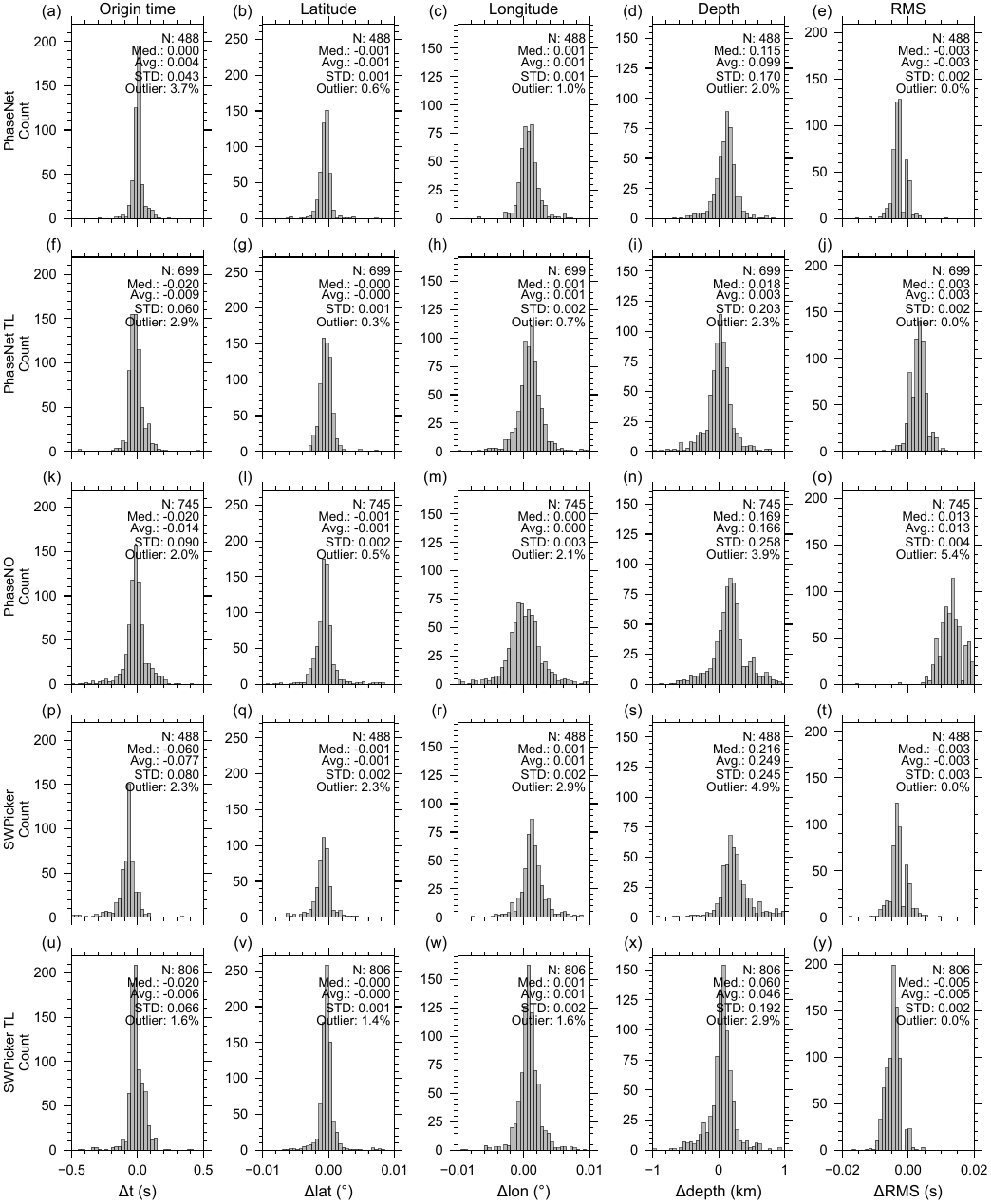}

\caption{Statistical comparison of seismic event catalogs derived using ISTI Catalog Picks and picks generated by deep-learning models (PhaseNO, PhaseNet, PhaseNet TL, SWPicker, and SWPicker TL) for the ISTI Test 1 dataset. $\Delta t$ denotes differences in origin time; $\Delta\mathrm{lat}$, $\Delta\mathrm{lon}$, and $\Delta\mathrm{depth}$ represent relative differences in latitude, longitude, and depth, respectively; and $\Delta\mathrm{RMS}$ denotes differences in root-mean-square arrival-time residuals. $N$ is the total number of matched events. Each panel reports the number of matched pairs, the median, and the mean. Event pairs were matched when derived from the same source waveform, by nearest corrected origin time within 5~s.}

\label{fig:main-9}

\end{figure*}

\begin{figure*}

\centering

\includegraphics[width=\textwidth]{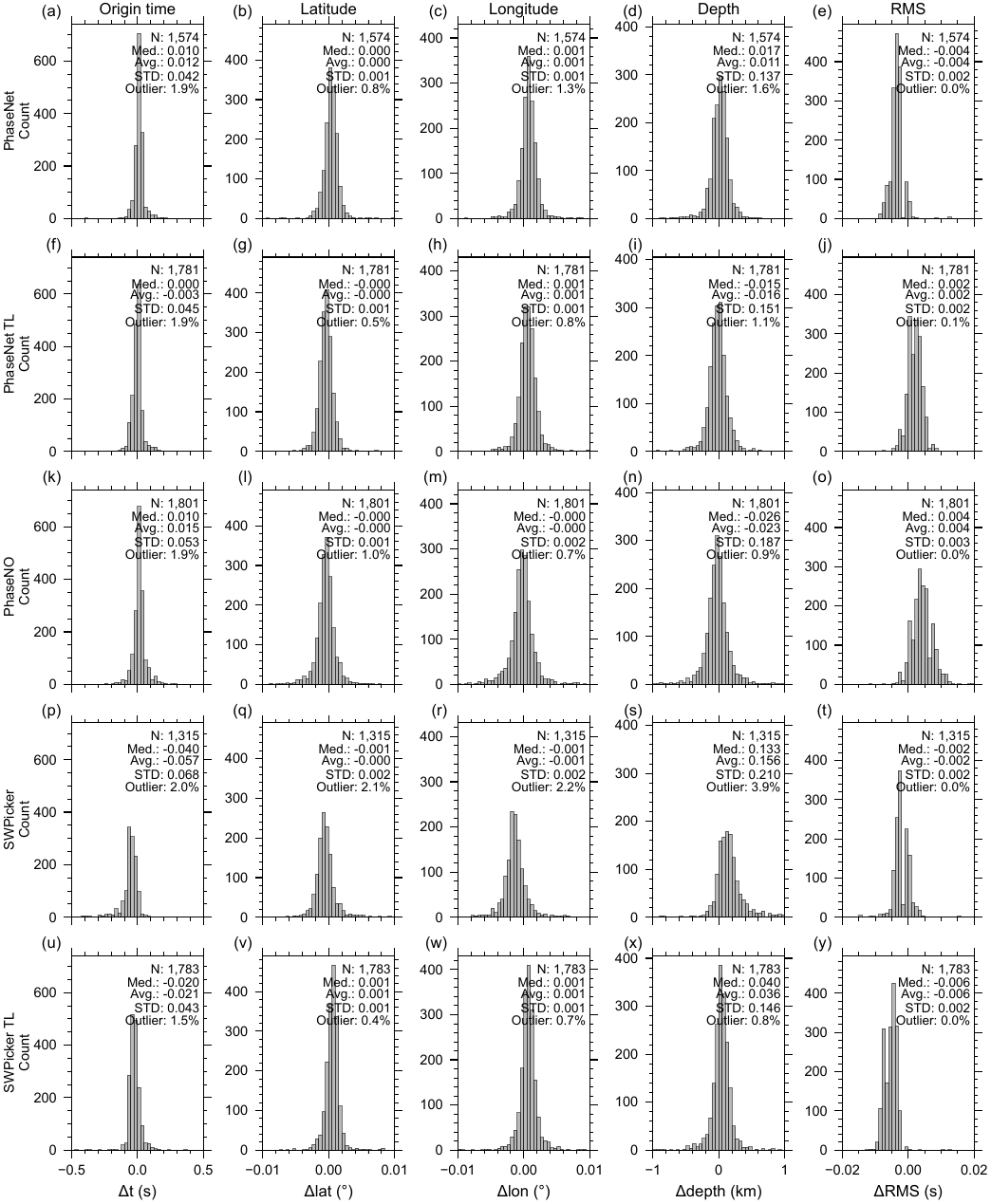}

\caption{Same as Figure~\ref{fig:main-9} but for the ISTI Test 2 dataset.}

\label{fig:main-10}

\end{figure*}

Event overlap is also summarized in the matched-location analyses (Figures~\ref{fig:main-9}--\ref{fig:main-10} and A20--A21; Appendix Table~A1), which report match counts and median absolute differences in origin time, relative latitude and longitude, depth, and HypoDD RMS. In Test 1, 806 SWPicker TL events matched the ISTI Catalog Pick-derived catalog. In Test 2, 1,801 PhaseNO events and 1,783 SWPicker TL events matched events in that catalog; thus, 205 PhaseNO events and 182 SWPicker TL events were unmatched. Unmatched events are candidates for additional detections, but the comparison alone cannot establish that they are previously undetected earthquakes: they may also reflect differences in association, event splitting or merging, or origin-time estimation.\par

\begin{table*}
\centering
\scriptsize
\setlength{\tabcolsep}{5pt}
\caption{Event-level precision, recall, and F1 relative to the ISTI Catalog Pick-derived reference catalogs. Events are paired one-to-one when derived from the same source waveform, by nearest corrected origin time within 5~s. $N_{\rm pred}/N_{\rm ref}$ gives model/reference catalog sizes after applying the geographic-validity filter for this matched-event analysis; matched events are true positives (TP), unmatched model events are false positives, and unmatched reference events are false negatives. The largest $N_{\rm pred}$, precision, recall, and F1 scores in each test are bold.}
\label{tab:event-level-metrics}
\begin{tabular}{llrrrrr}
\hline
Test & Picker & $N_{\rm pred}/N_{\rm ref}$ & Matched (TP) & Precision (\%) & Recall (\%) & F1 (\%) \\
\hline
Test 1 & PhaseNet & 517/926 & 488 & 94.4 & 52.7 & 67.6 \\
 & PhaseNet TL & 748/926 & 699 & 93.4 & 75.5 & 83.5 \\
 & PhaseNO & 817/926 & 745 & 91.2 & 80.5 & 85.5 \\
 & SWPicker & 515/926 & 488 & \textbf{94.8} & 52.7 & 67.7 \\
 & SWPicker TL & \textbf{882}/926& \textbf{806} & 91.4 & \textbf{87.0} & \textbf{89.2} \\
\hline
Test 2 & PhaseNet & 1,610/1,899 & 1,574 & 97.8 & 82.9 & 89.7 \\
 & PhaseNet TL & 1,955/1,899 & 1,781 & 91.1 & 93.8 & \textbf{92.4} \\
 & PhaseNO & \textbf{2,006}/1,899& \textbf{1,801} & 89.8 & \textbf{94.8} & 92.2 \\
 & SWPicker & 1,325/1,899 & 1,315 & \textbf{99.2} & 69.2 & 81.6 \\
 & SWPicker TL & 1,965/1,899 & 1,783 & 90.7 & 93.9 & 92.3 \\
\hline
Test 3 & PhaseNet & 2,625/3,795 & 2,443 & 93.1 & 64.4 & 76.1 \\
 & PhaseNet TL & 3,501/3,795 & 3,075 & 87.8 & 81.0 & 84.3 \\
 & PhaseNO & 3,860/3,795 & 3,184 & 82.5 & 83.9 & 83.2 \\
 & SWPicker & 1,915/3,795 & 1,836 & \textbf{95.9} & 48.4 & 64.3 \\
 & SWPicker TL & \textbf{4,093}/3,795& \textbf{3,335} & 81.5 & \textbf{87.9} & \textbf{84.6} \\
\hline
Test 4 & PhaseNet & 351/1,218 & 213 & 60.7 & 17.5 & 27.2 \\
 & PhaseNet TL & 874/1,218 & 491 & 56.2 & 40.3 & 46.9 \\
 & PhaseNO & 1,010/1,218 & 522 & 51.7 & 42.9 & 46.9 \\
 & SWPicker & 578/1,218 & 467 & \textbf{80.8} & 38.3 & 52.0 \\
 & SWPicker TL & \textbf{1,083}/1,218& \textbf{615} & 56.8 & \textbf{50.5} & \textbf{53.5} \\
\hline
\end{tabular}
\end{table*}

\subsection{Travel-time residuals}

\begin{figure*}

\centering

\includegraphics[width=\textwidth]{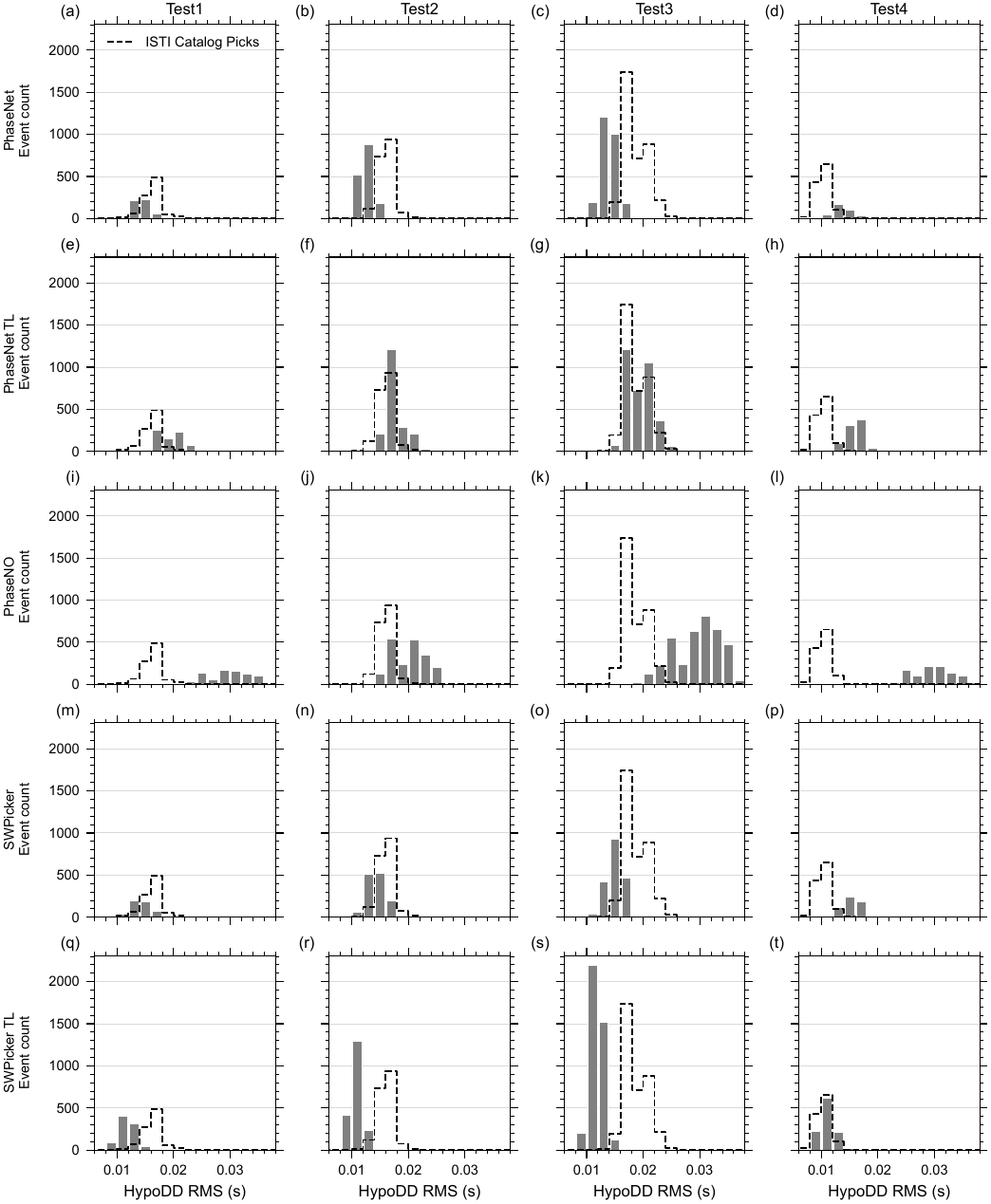}

\caption{HypoDD RMS residual distributions for the five picker catalogs (gray histograms) and the ISTI Catalog Picks reference (dashed outlines) across the four test datasets.}

\label{fig:main-11}

\end{figure*}

Table~\ref{tab:rms-medians} summarizes the median HypoDD RMS residuals across models and tests; Figure~\ref{fig:main-11} shows their distributions. PhaseNO had the largest median RMS among the deep-learning-derived catalogs in each test (0.020--0.030~s), while SWPicker TL had the lowest median RMS across all four tests (0.010--0.012~s). Relative to ISTI Catalog Picks, SWPicker TL had lower median RMS in Tests 1--3 (0.012, 0.010, and 0.011~s, compared with 0.016, 0.016, and 0.018~s) and the same median in Test 4 (0.010~s).\par

\begin{table*}
\centering
\caption{Median HypoDD root-mean-square (RMS) travel-time residuals, in seconds, for each method and ISTI test. Boldface marks the smallest median in each test; ties are also bolded.}
\label{tab:rms-medians}
\begin{tabular}{lrrrr}
\hline
Method & Test 1 & Test 2 & Test 3 & Test 4 \\
\hline
ISTI Catalog Picks & 0.016 & 0.016 & 0.018 & \textbf{0.010} \\
PhaseNet           & 0.014 & 0.012 & 0.013 & 0.013 \\
PhaseNet TL        & 0.019 & 0.017 & 0.019 & 0.016 \\
PhaseNO            & 0.030 & 0.020 & 0.030 & 0.030 \\
SWPicker           & 0.014 & 0.014 & 0.014 & 0.015 \\
SWPicker TL        & \textbf{0.012} & \textbf{0.010} & \textbf{0.011} & \textbf{0.010} \\
\hline
\end{tabular}
\end{table*}

\subsection{Magnitude of completeness}

\begin{figure*}
\centering
\includegraphics[width=\textwidth]{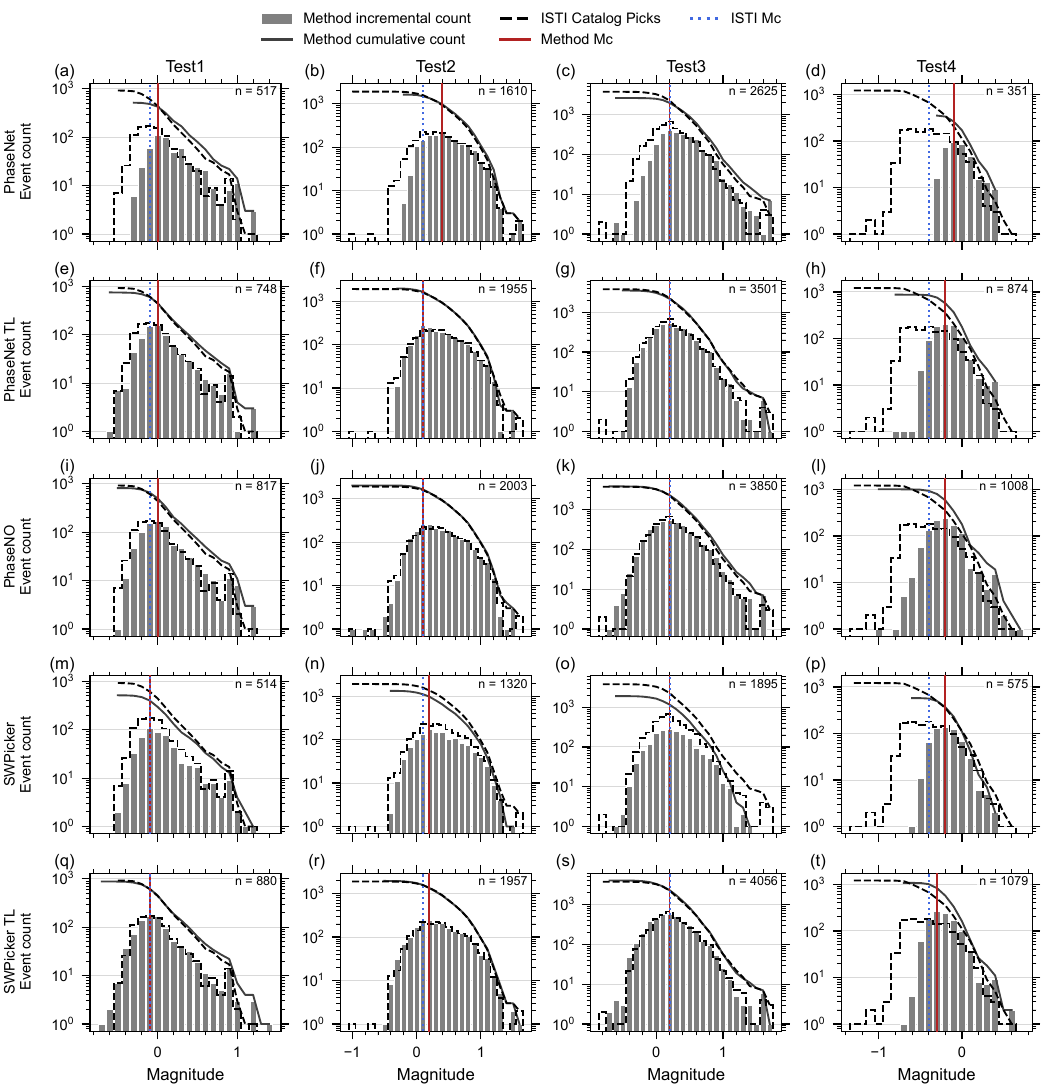}
\caption{Magnitude-frequency distributions for the PhaseNet, PhaseNet TL, PhaseNO, SWPicker, and SWPicker TL catalogs and the ISTI Catalog Pick-derived reference catalogs across Tests 1--4. $M_c$ denotes the magnitude of completeness, estimated as the maximum-curvature point of each distribution using 0.1-magnitude bins. The solid red and dotted blue vertical lines indicate the model and ISTI $M_c$ estimates, respectively.}
\label{fig:magnitude-completeness}
\end{figure*}

For a descriptive completeness analysis, we estimated event magnitudes using an empirical P-wave amplitude--distance relation fitted to ISTI catalog magnitudes from Tests 1--3 and evaluated on Test 4. The estimates used filtered raw counts without instrument-response or station corrections and are not a portable local-magnitude calibration. The held-out station-pick RMSE was 0.274 magnitude units. We estimated magnitude of completeness ($M_c$) from the maximum-curvature point of magnitude-frequency distributions binned at 0.1-magnitude intervals \citep{wiemer_minimum_2000}. Estimates and event counts at or above the estimated threshold are reported in Table~\ref{tab:magnitude-completeness}; the distributions are shown in Figure~\ref{fig:magnitude-completeness}. SWPicker TL had $M_c$ estimates of $-0.1$, 0.2, 0.2, and $-0.3$ for Tests 1--4, compared with $-0.1$, 0.1, 0.2, and $-0.4$ for the ISTI Catalog Pick-derived catalogs. PhaseNO had corresponding $M_c$ estimates of 0.0, 0.1, 0.2, and $-0.2$.

The SWPicker TL estimates, based on 880, 1,957, 4,056, and 1,079 valid magnitudes, respectively, did not show a consistent reduction in $M_c$ relative to ISTI. Validation against an independent event set would be needed to support a completeness comparison.\par

\begin{table*}
\centering
\scriptsize
\setlength{\tabcolsep}{5pt}
\caption{Maximum-curvature magnitude-of-completeness estimates ($M_c$) for each event catalog and test. Values in parentheses give the number of events at or above the estimated $M_c$ divided by the number with valid magnitudes in the magnitude-analysis catalog. Magnitudes were binned at 0.1-unit intervals.}
\label{tab:magnitude-completeness}
\begin{tabular}{lrrrr}
\hline
Catalog & Test 1 & Test 2 & Test 3 & Test 4 \\
\hline
PhaseNet & 0.0 (427/517) & 0.4 (964/1610) & 0.2 (1984/2625) & $-$0.1 (263/351) \\
PhaseNet TL & 0.0 (451/748) & 0.1 (1637/1955) & 0.2 (2170/3501) & $-$0.2 (570/874) \\
PhaseNO & 0.0 (502/817) & 0.1 (1628/2003) & 0.2 (2312/3850) & $-$0.2 (583/1008) \\
SWPicker & $-$0.1 (402/514) & 0.2 (969/1320) & 0.2 (1161/1895) & $-$0.2 (367/575) \\
SWPicker TL & $-$0.1 (625/880) & 0.2 (1344/1957) & 0.2 (2314/4056) & $-$0.3 (831/1079) \\
ISTI Catalog Picks & $-$0.1 (615/923) & 0.1 (1565/1895) & 0.2 (2270/3766) & $-$0.4 (673/1215) \\
\hline
\end{tabular}
\end{table*}

\section{Discussion and Conclusions}

\subsection{Discussion}

Fine-tuning substantially changed the behavior of the picker within the SEMISI workflow. SWPicker TL yielded more relocated events than SWPicker in all four tests and produced the largest deep-learning-derived catalogs in Tests 1, 3, and 4; PhaseNO yielded the largest in Test 2 (Table~\ref{tab:hypodd-counts}). SWPicker TL also achieved the highest event-level F1 relative to the ISTI pick-derived reference in Tests 1, 3, and 4, while PhaseNet TL ranked highest in Test 2 (Table~\ref{tab:event-level-metrics}). Because the four test sites are entirely separate from the sites in the ISTI training data, these gains reflect transfer to unseen industrial sites rather than fitting to the stations and noise of the test sites. Fine-tuning helped both pickers: F1 rose from 67.6\% to 83.5\%, 89.7\% to 92.4\%, 76.1\% to 84.3\%, and 27.2\% to 46.9\% in Tests 1--4 when PhaseNet was fine-tuned, while SWPicker TL differed from PhaseNet TL by at most 6.6 percentage points. This suggests that exposure to industrial-site waveforms, rather than the specific pretraining set, accounts for most of the improvement. SWPicker TL was clearly ahead of PhaseNet TL only in Tests 1 and 4, which are the tests with smaller-magnitude events (Table~\ref{tab:isti-tests}). The ISTI TRAIN waveforms were also included in pretraining, so this comparison evaluates an additional fine-tuning step rather than the effect of introducing those data for the first time. Differences in picker thresholds and in the picks passed to downstream processing also limit attribution of differences among models to training alone.\par

The gains in yield entail a trade-off in reference-relative agreement. Fine-tuning raised recall substantially but lowered precision: in Test 3, for example, recall increased from 48.4\% for SWPicker to 87.9\% for SWPicker TL, while precision decreased from 95.9\% to 81.5\%. Agreement was lower for all methods in Test 4, where SWPicker TL matched 615 of 1,218 reference events. Test 4 has the fewest stations and the largest nearest-station spacing among the test datasets (Table~\ref{tab:isti-tests}), and its events are of smaller magnitude; these differences may contribute, but we did not test their effect. Unmatched events warrant inspection, but they cannot be classified as true or false detections from catalog matching alone: association, event splitting or merging, and origin-time differences can also affect matches. The reference itself is produced by processing ISTI picks through the same association and location sequence, and the 5-s matching window can pair distinct events. Independent review of unmatched waveforms and sensitivity tests of the matching rule would help distinguish these possibilities.\par

The maps and depth profiles show differences in clustering and depth distributions among catalogs, but they do not establish which locations are more accurate. For events matched to the reference, the median absolute depth difference for SWPicker TL was 0.08--0.12~km in Tests 1--3 and 0.21~km in Test 4 (Appendix Table~A1); these differences measure agreement with a pick-derived reference, not error. SWPicker TL had the lowest median HypoDD RMS among the deep-learning-derived catalogs in all four tests, and its median was lower than or equal to the ISTI reference median (Table~\ref{tab:rms-medians}; Figure~\ref{fig:main-11}). This indicates a closer fit to the differential travel-time observations used in each catalog, subject to differences in the events and observations retained. It does not demonstrate better absolute locations. Comparisons on common events and observations, together with independent location constraints and uncertainty estimates, would provide a stronger assessment of location performance.\par

The magnitude-frequency analysis likewise provides a descriptive comparison rather than evidence of improved completeness. SWPicker TL did not consistently lower the estimated $M_c$ relative to the ISTI reference, and the empirical magnitude relation uses uncorrected counts and lacks independent event-set validation. Future work should validate candidate events and calibrate magnitudes with response-corrected data before using these distributions to assess completeness. The 289-s Test 1 run demonstrates that the implemented chain can be executed on a CPU, but one timing measurement does not establish operational latency or a speed advantage over another workflow.\par

\subsection{Conclusions}

We evaluated a fine-tuned phase picker within an integrated detection-and-location workflow on four industrial test datasets from sites not seen during training. Fine-tuning SWPicker on industrial-site waveforms increased relocated-event yield in all four tests, and SWPicker TL achieved the highest reference-relative F1 among the deep-learning pickers in three tests, with recall of 87--94\% in Tests 1--3 at lower precision than SWPicker. Fine-tuned PhaseNet performed comparably in two of the tests, suggesting that fine-tuning on industrial data accounts for most of the benefit. Agreement with the reference was much lower in Test 4 for all pickers. The SWPicker TL catalogs also had the lowest median differential travel-time residuals among the deep-learning-derived catalogs, but estimated magnitudes of completeness did not improve consistently. These findings support further evaluation of SEMISI as an integrated monitoring workflow. Independent event validation, calibrated magnitudes, and reference locations are needed to determine detection completeness and location accuracy, and repeated training runs would establish how robust the differences between pickers are.\par

\section{Data Availability Statement}

ISTI waveform data and metadata are subject to distribution restrictions. Please contact joshstachnik@isti.com for future updates to data access. The original PhaseNet model and open benchmark datasets (STEAD, INSTANCE, TXED, and CEED) are available through SeisBench \citep{woollam2022seisbench}. The PhaseNO model is available at \url{https://github.com/sun-hongyu/PhaseNO} (accessed September 2026).\par

\section{Acknowledgements}

This project RECONNECT (Real-time inducEd seismiCity fOrecasts learNiNg sEismic CaTalogs) is supported by funding bearing award number: L110-1608 from the U.S. Department of Energy’s Office of Fossil Energy and Carbon Management via the Technology Commercialization Fund (TCF), which is administered by the Office of Technology Commercialization. The TCF aims to promote the commercialization of DOE National Lab, plant, and site technologies and build out the National Lab commercialization ecosystem. This work is funded through DOE Office of Technology Transitions Core Laboratory Infrastructure for Market Readiness. This work has been authored in part by UT-Battelle, LLC, under contract DE-AC05-00OR22725 with the US Department of Energy (DOE). The U.S. Government retains, and the publisher, by accepting the article for publication, acknowledges that the U.S. Government retains a nonexclusive, paid-up, irrevocable, worldwide license to publish or reproduce the published form of this manuscript, or allow others to do so, for U.S. Government purposes. The views and conclusions contained in this document are those of the authors and should not be interpreted as necessarily representing the official policies, either expressed or implied, of the U.S. Government. DOE will provide public access to these results of federally sponsored research in accordance with the DOE Public Access Plan (http://energy.gov/downloads/doe-public-access-plan, last accessed November 2026). The work was performed under the auspices of the U.S. Department of Energy by Lawrence Livermore National Laboratory under Contract DE-AC52-07NA27344. This is LLNL Contribution Number LLNL-JRNL-2027187-DRAFT. The authors acknowledge that there are no conflicts of interest recorded.\par

\bibliographystyle{plainnat}
\bibliography{references}

\clearpage
\appendix
\renewcommand{\thefigure}{A\arabic{figure}}
\renewcommand{\thetable}{A\arabic{table}}
\setcounter{figure}{0}
\setcounter{table}{0}

\section*{Appendix}

\begin{figure*}

\centering

\includegraphics[width=\textwidth]{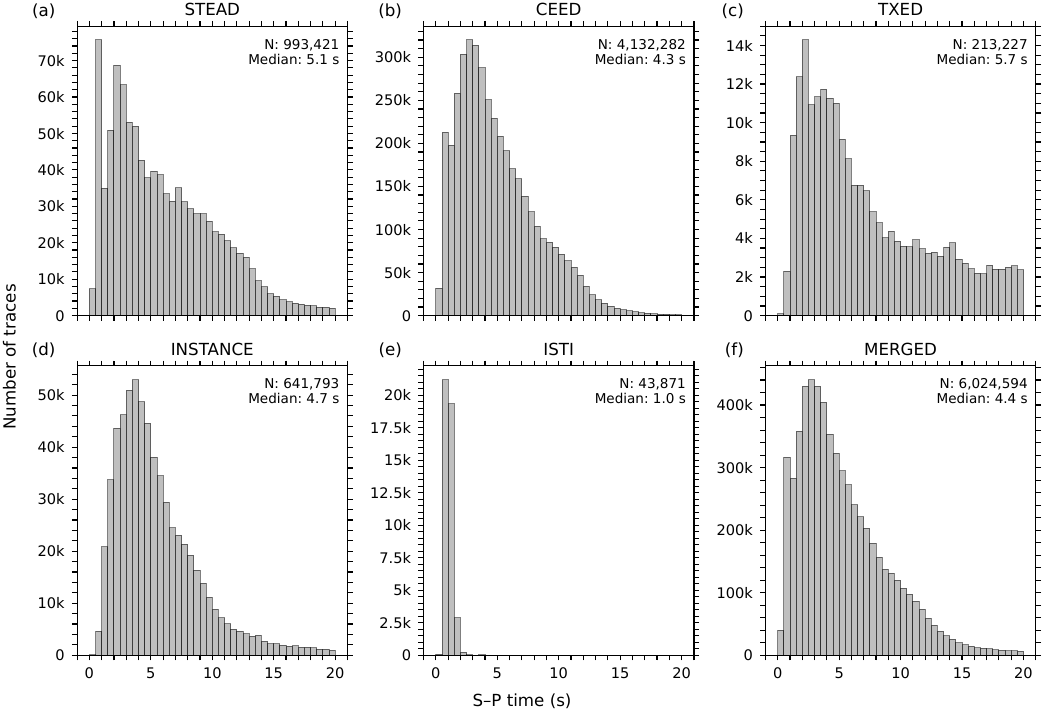}

\caption{Same as Figure 2 of the main text, but with an independent y-axis scale for each panel.}

\label{fig:s-sp-alt}

\end{figure*}

\begin{figure*}

\centering

\includegraphics[width=\textwidth]{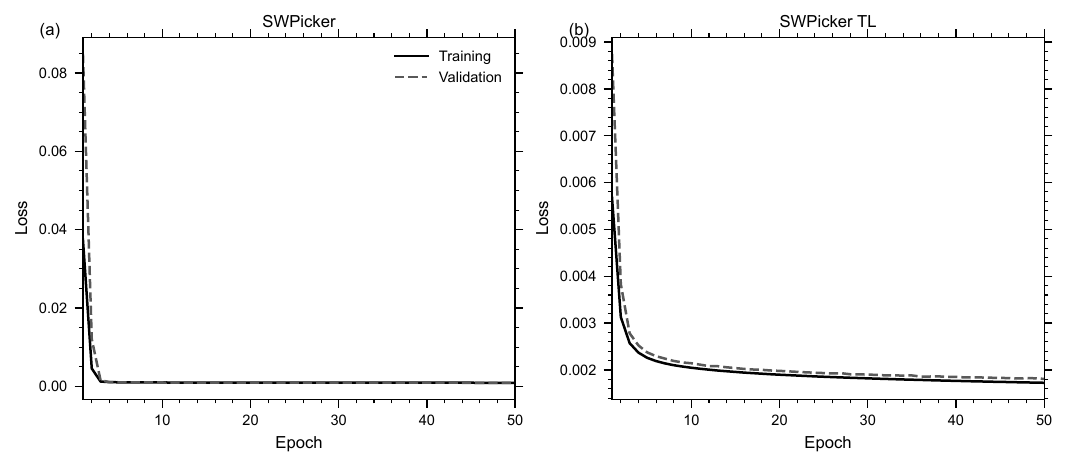}

\caption{Learning curves for the training and validation sets. (a) Pretraining of the SWPicker model. (b) Transfer learning of the SWPicker TL model.}

\label{fig:s-learning}

\end{figure*}

\begin{figure*}

\centering

\includegraphics[width=\textwidth]{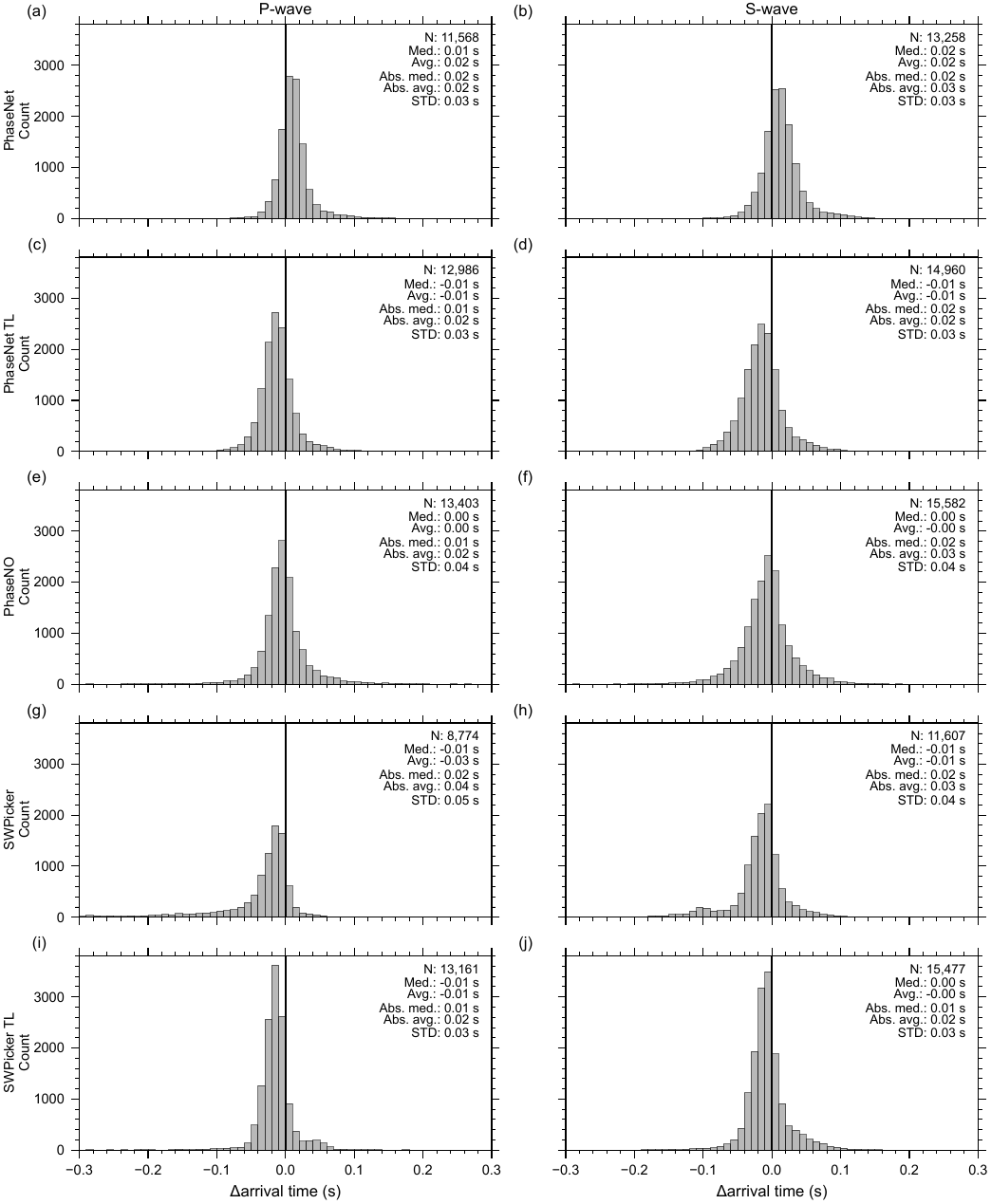}

\caption{Same as Figure 4 of the main text, but for the ISTI Test 2 dataset.}

\label{fig:s-arr-t2}

\end{figure*}

\begin{figure*}

\centering

\includegraphics[width=\textwidth]{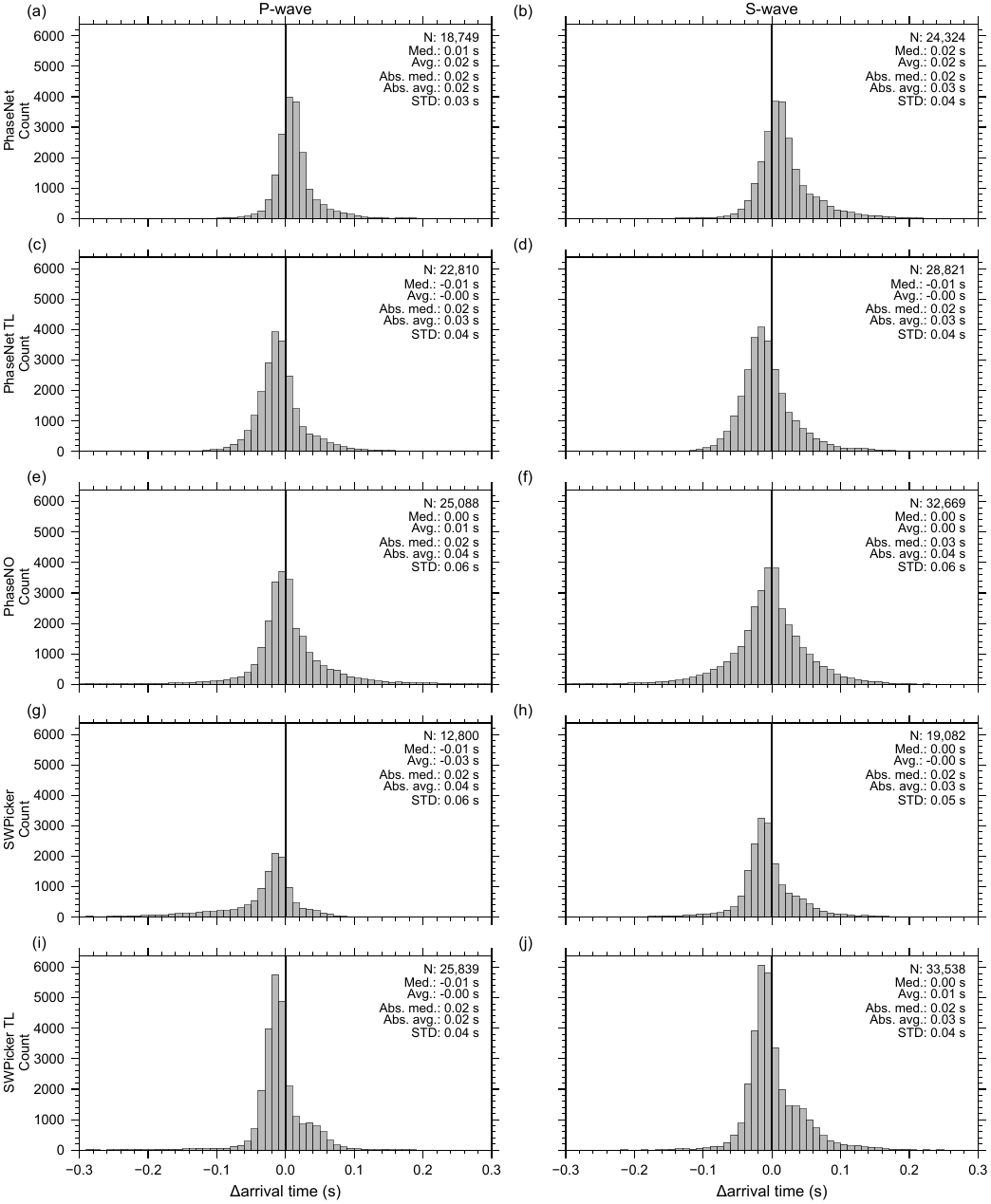}

\caption{Same as Figure~\ref{fig:s-arr-t2}, but for the ISTI Test 3 dataset.}

\label{fig:s-arr-t3}

\end{figure*}

\begin{figure*}

\centering

\includegraphics[width=\textwidth]{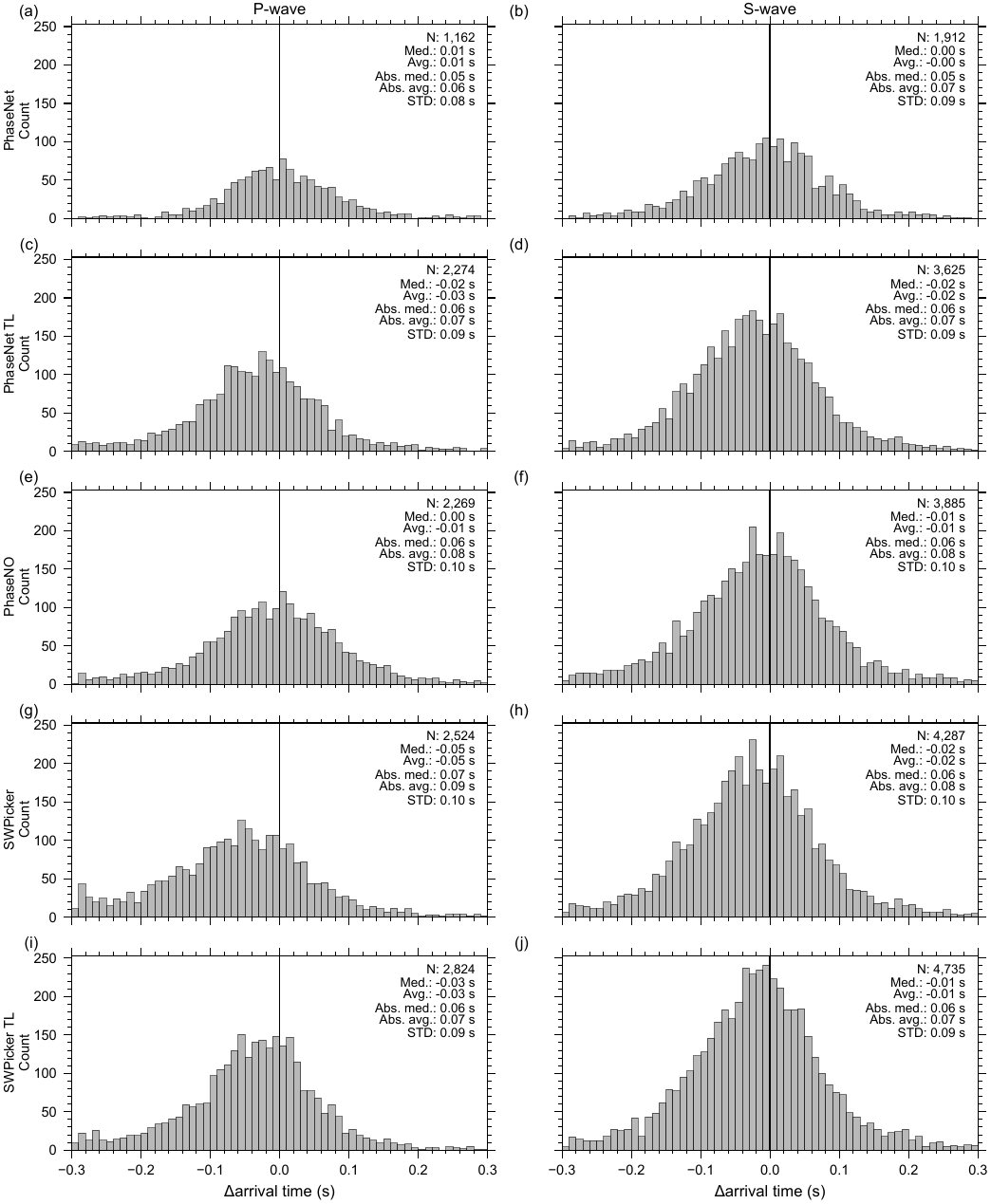}

\caption{Same as Figure~\ref{fig:s-arr-t2}, but for the ISTI Test 4 dataset.}

\label{fig:s-arr-t4}

\end{figure*}

\begin{figure*}
\centering
\includegraphics[width=\textwidth,height=0.39\textheight,keepaspectratio]{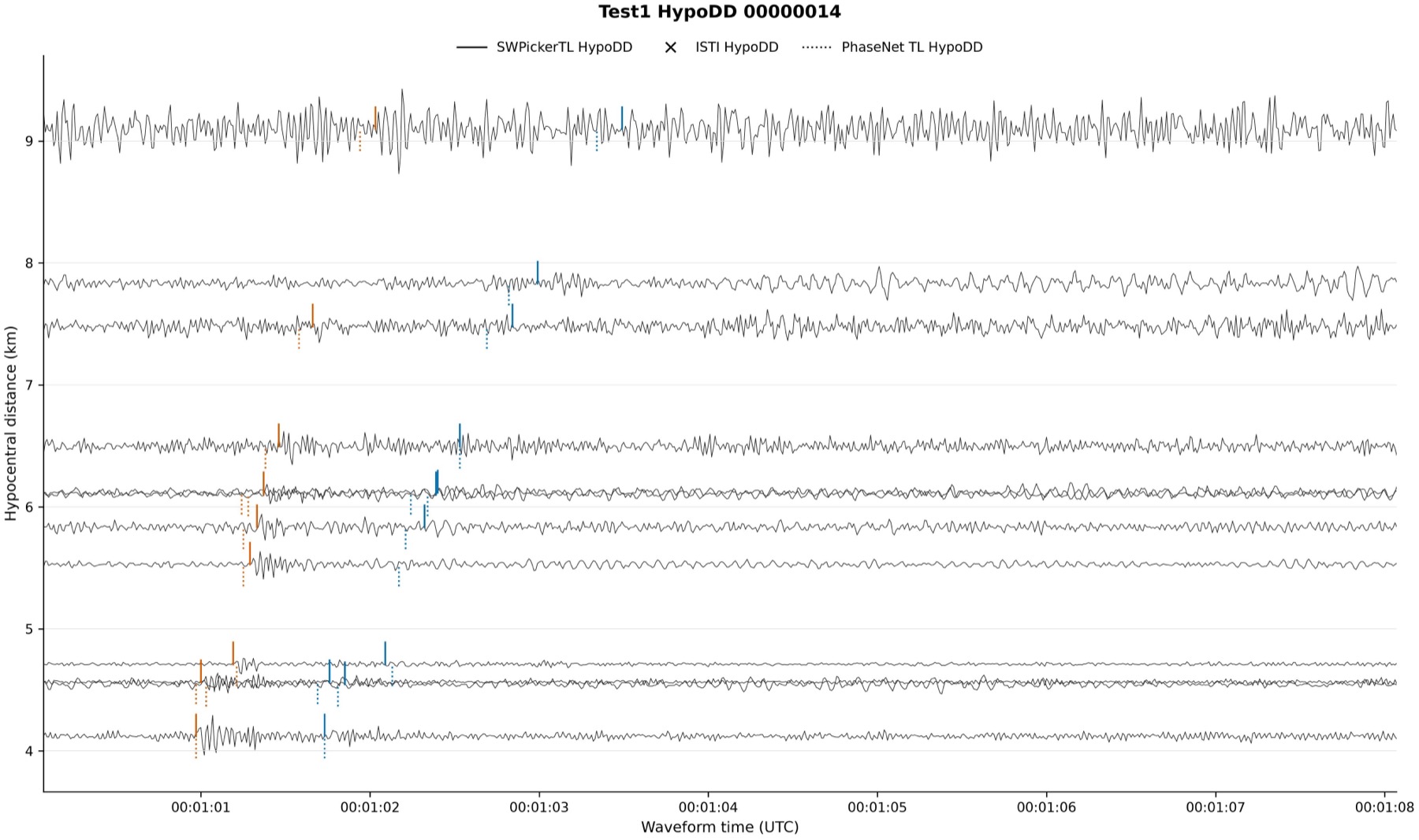}
\caption{Test 1 waveform panel for event 00000014.}
\label{fig:s-wf-first}
\includegraphics[width=\textwidth,height=0.39\textheight,keepaspectratio]{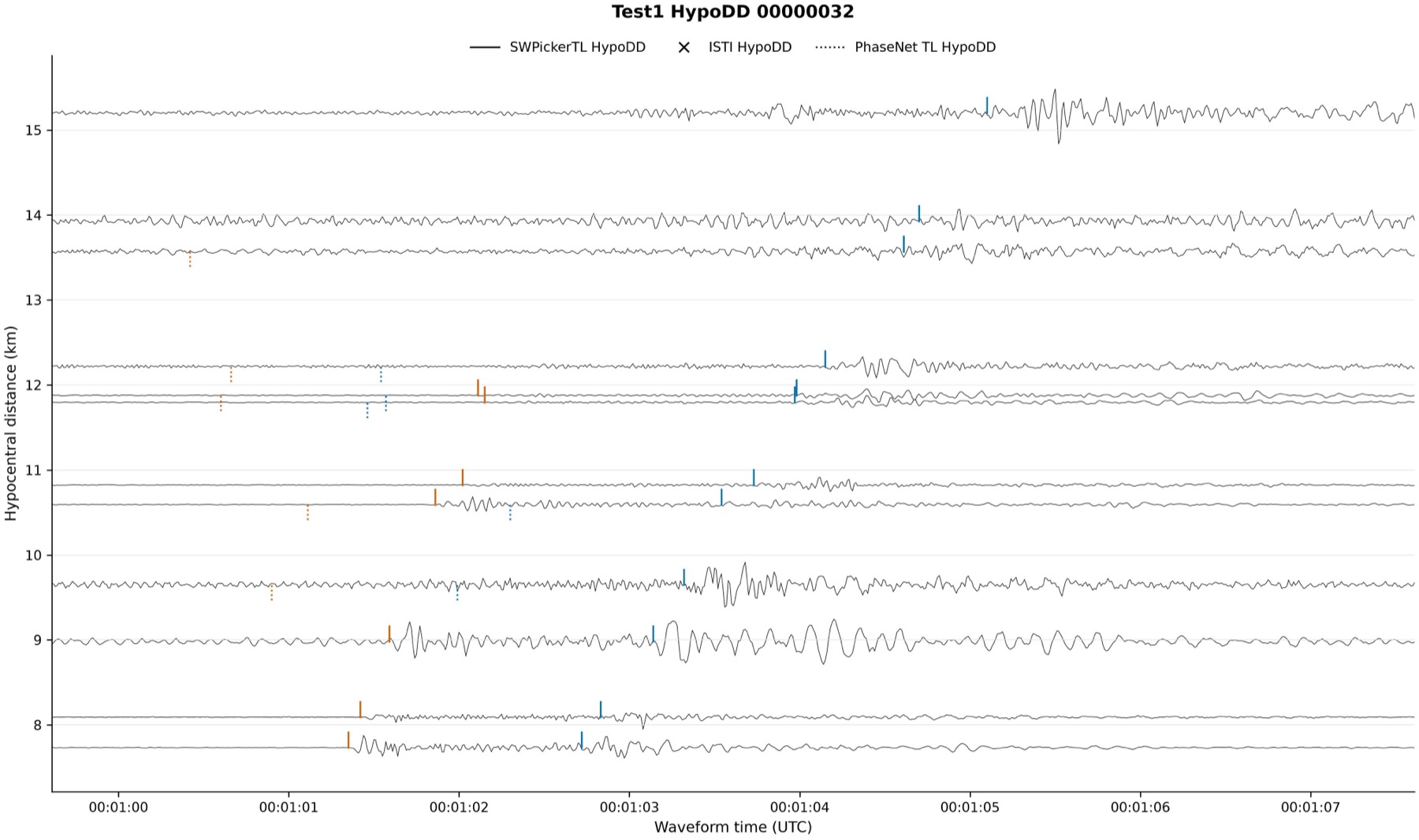}
\caption{Test 1 waveform panel for event 00000032.}
\end{figure*}

\begin{figure*}
\centering
\includegraphics[width=\textwidth,height=0.39\textheight,keepaspectratio]{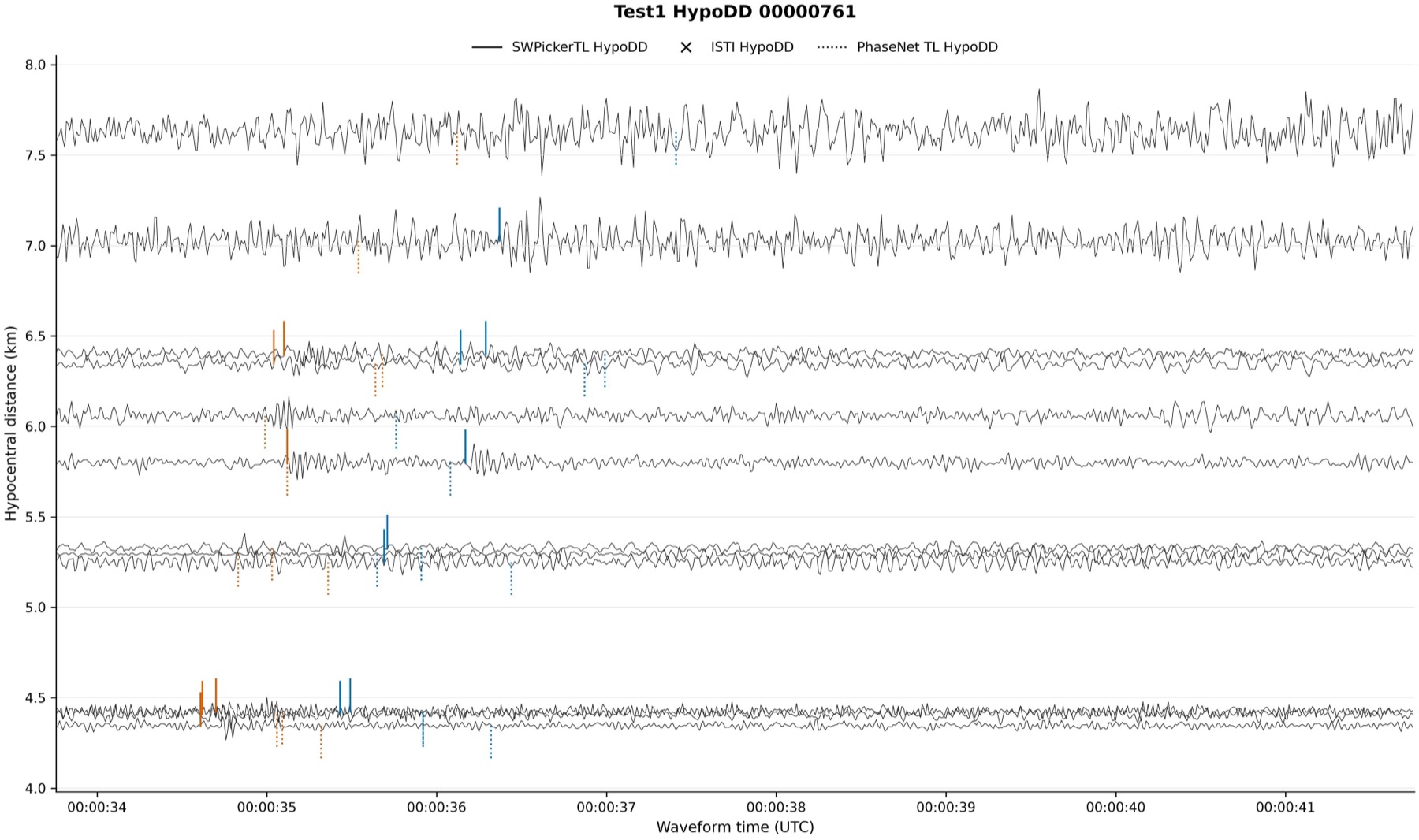}
\caption{Test 1 waveform panel for event 00000761.}
\includegraphics[width=\textwidth,height=0.39\textheight,keepaspectratio]{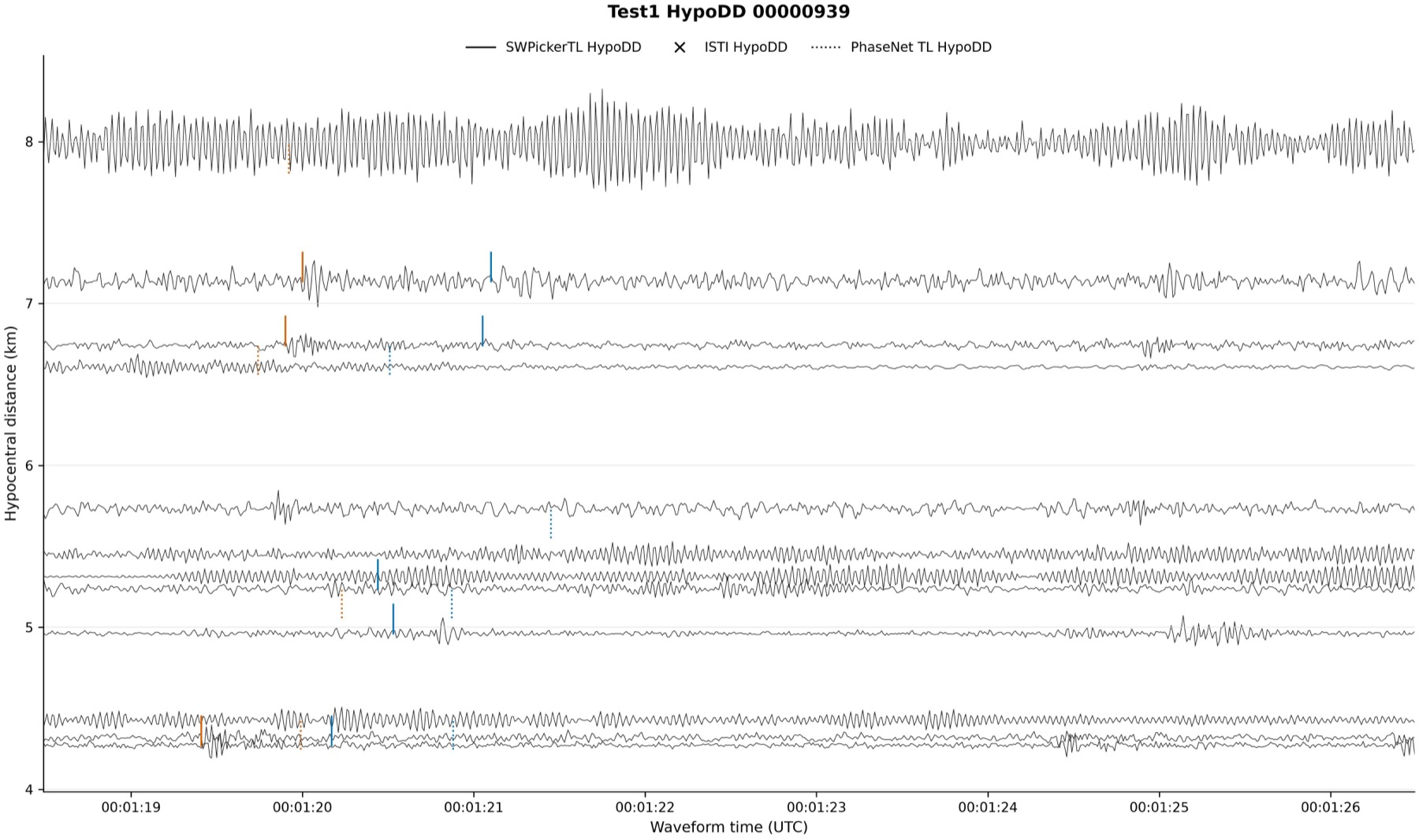}
\caption{Test 1 waveform panel for event 00000939.}
\label{fig:s-wf-last}
\end{figure*}

\begin{figure*}

\centering

\includegraphics[width=\textwidth]{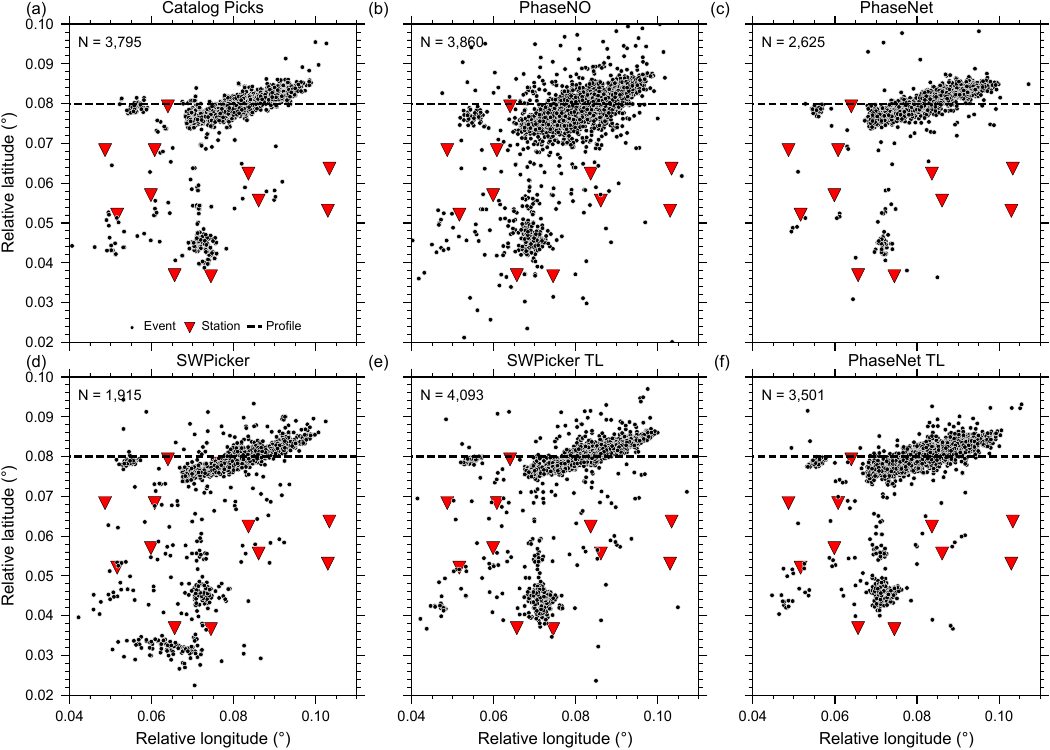}

\caption{Same as Figure 5 of the main text, but for the ISTI Test 3 dataset. The dashed line indicates the depth profile shown in Figure~\ref{fig:s-prof-t3}.}

\label{fig:s-map-t3}

\end{figure*}

\begin{figure*}

\centering

\includegraphics[width=\textwidth]{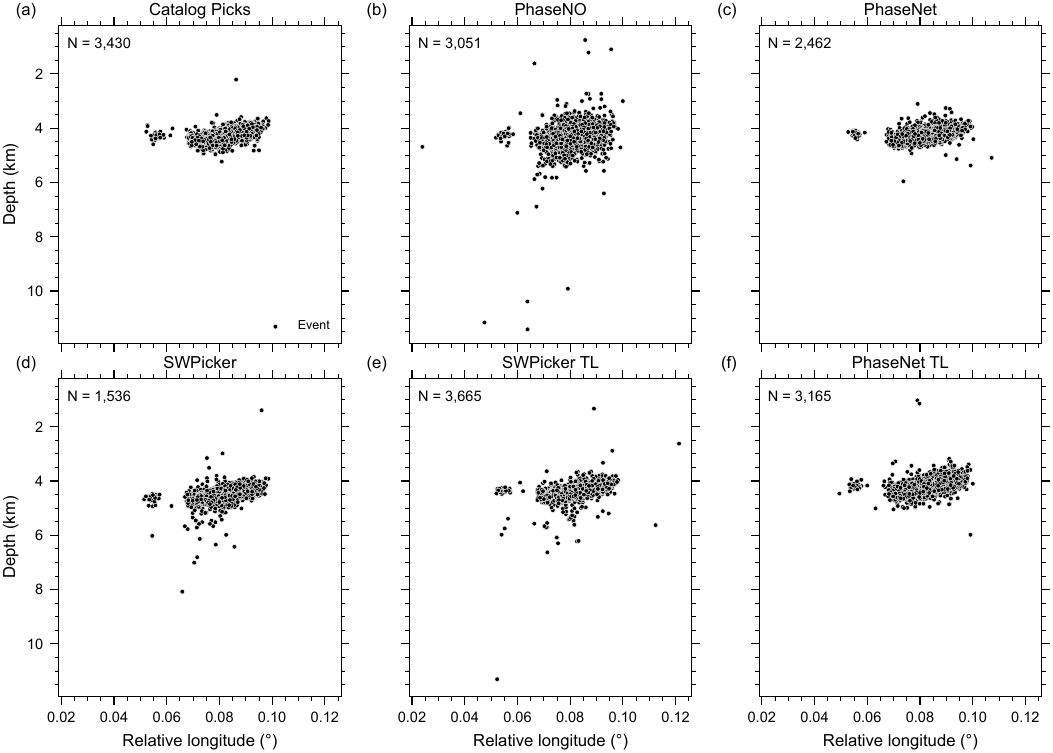}

\caption{Same as Figure 6 of the main text, but for the ISTI Test 3 dataset.}

\label{fig:s-prof-t3}

\end{figure*}

\begin{figure*}

\centering

\includegraphics[width=\textwidth]{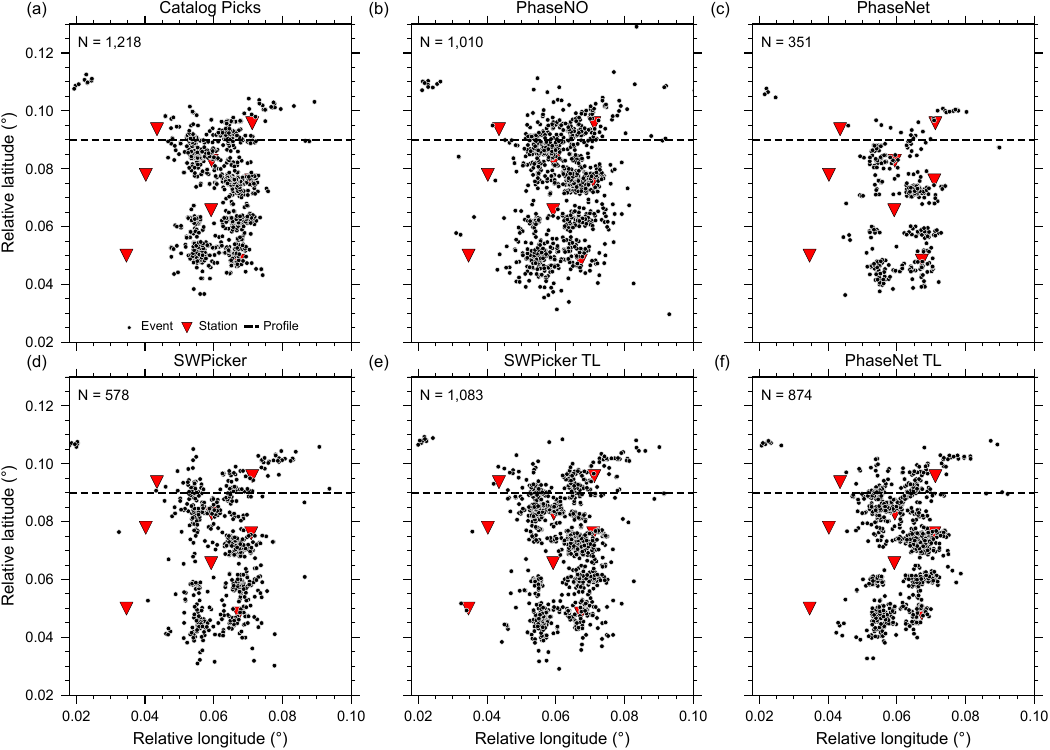}

\caption{Same as Figure~\ref{fig:s-map-t3}, but for the ISTI Test 4 dataset.}

\label{fig:s-map-t4}

\end{figure*}

\begin{figure*}

\centering

\includegraphics[width=\textwidth]{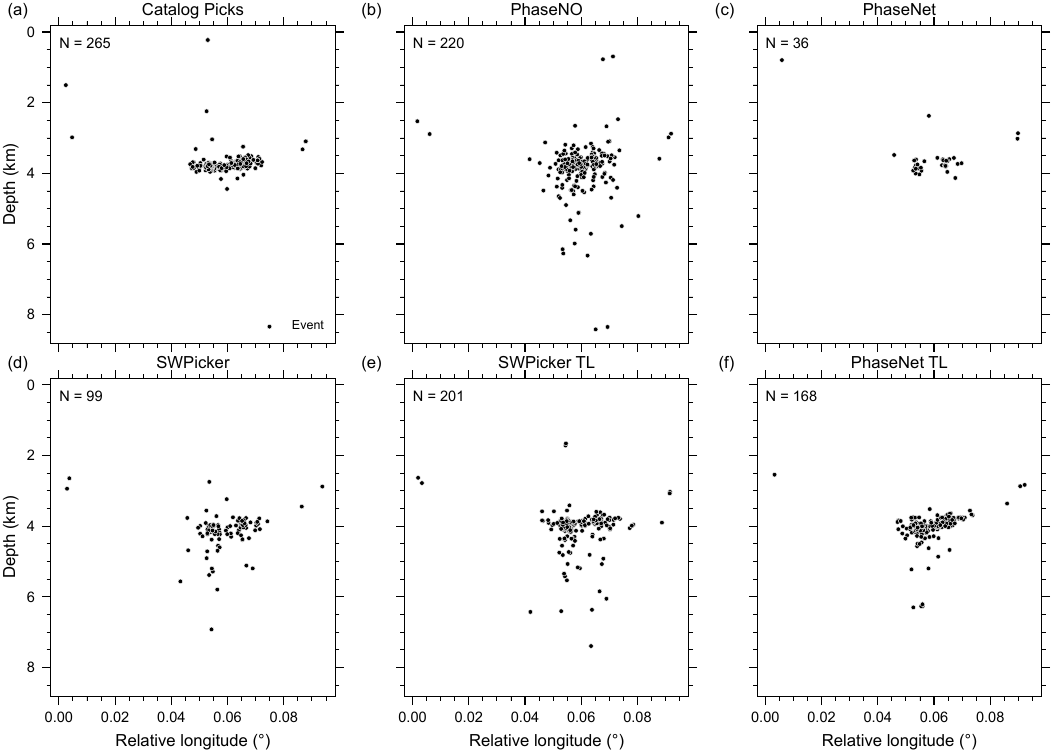}

\caption{Same as Figure~\ref{fig:s-prof-t3}, but for the ISTI Test 4 dataset.}

\label{fig:s-prof-t4}

\end{figure*}

\begin{figure*}

\centering

\includegraphics[width=\textwidth]{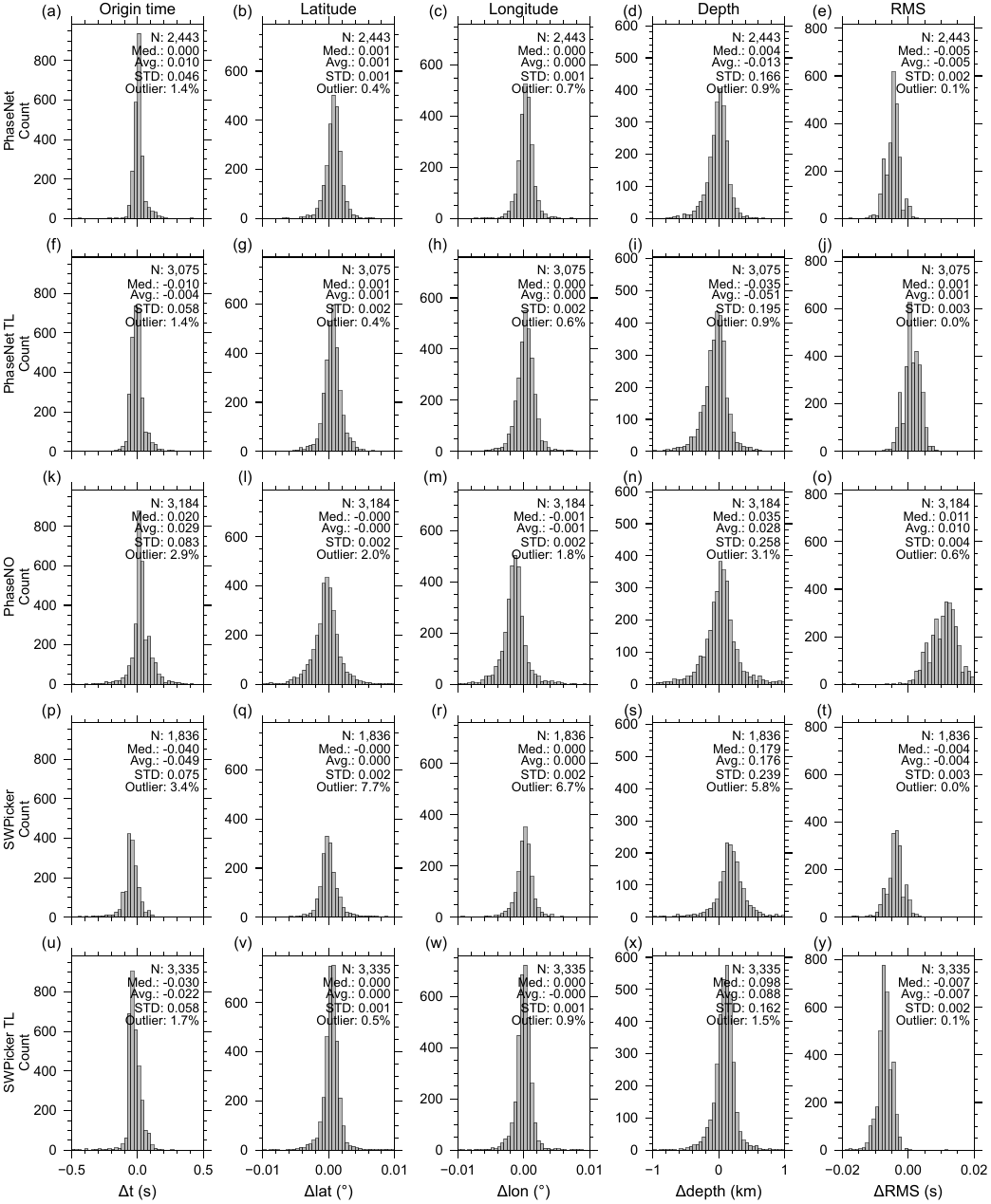}

\caption{Same as Figure 9 of the main text, but for the ISTI Test 3 dataset.}

\label{fig:s-cat-t3}

\end{figure*}

\begin{figure*}

\centering

\includegraphics[width=\textwidth]{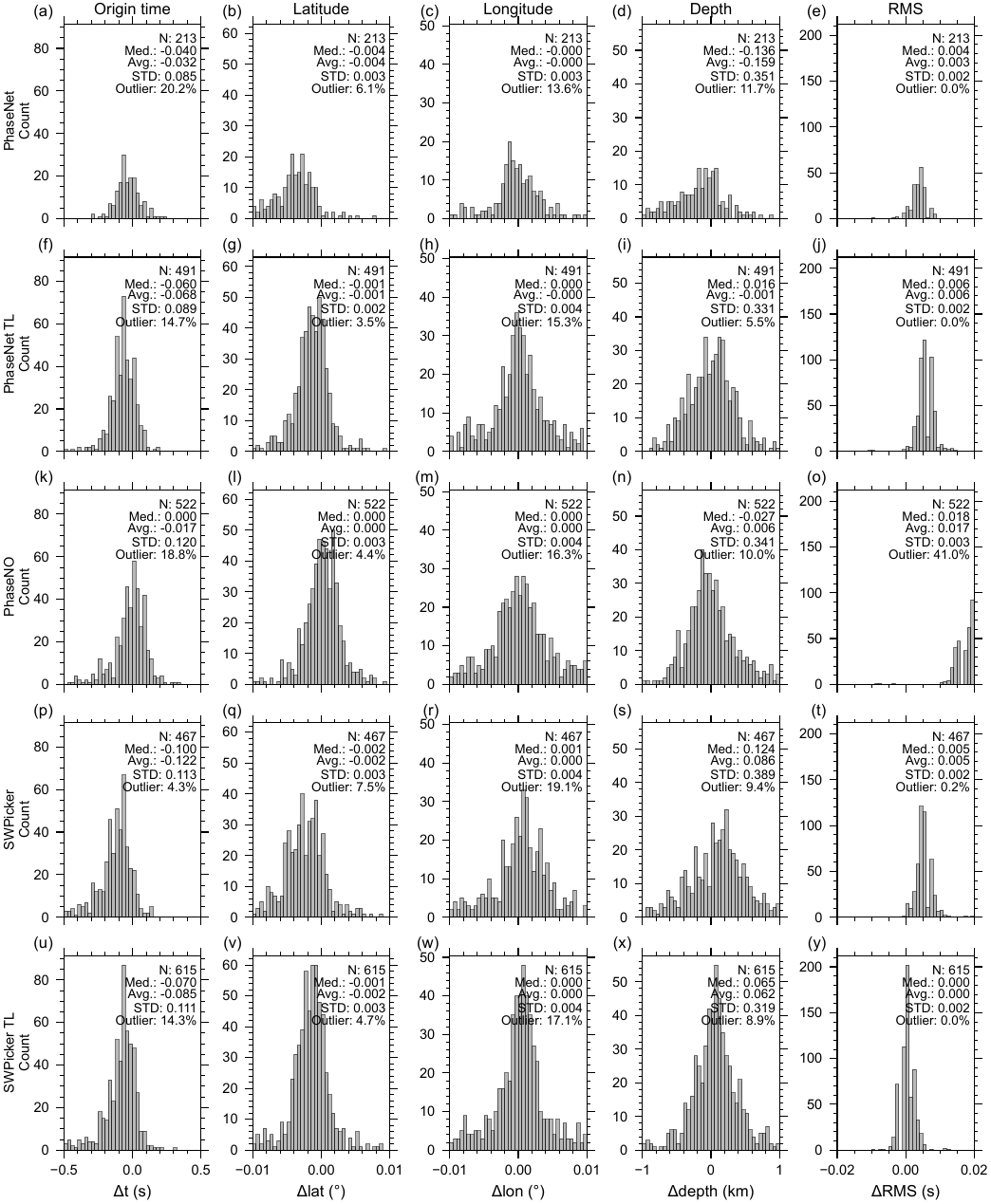}

\caption{Same as Figure~\ref{fig:s-cat-t3} but for the ISTI Test 4 dataset.}

\label{fig:s-cat-t4}

\end{figure*}

\noindent This appendix accompanies the main text. It contains matched-event statistics (Table~\ref{tab:matched-event-statistics}); an alternative-scale version of the S--P-time distributions (Figure~\ref{fig:s-sp-alt}); learning curves (Figure~\ref{fig:s-learning}); arrival-time comparisons for the ISTI tests not shown in the main text (Figures~\ref{fig:s-arr-t2}--\ref{fig:s-arr-t4}); Test 1 waveform panels for candidate additional events (Figures~\ref{fig:s-wf-first}--\ref{fig:s-wf-last}); map-view, depth-profile, and catalog-comparison figures for the remaining ISTI tests (Figures~\ref{fig:s-map-t3}--\ref{fig:s-cat-t4}). The corresponding figures for Test 1, and the map, depth-profile, and catalog-comparison figures for Test 2, are in the main text.\par

\begin{table*}
\centering
\scriptsize
\setlength{\tabcolsep}{4pt}
\renewcommand{\arraystretch}{1.08}
\caption{Matched-event counts and median absolute differences between each deep-learning-derived HypoDD catalog and the ISTI Catalog Pick-derived reference catalog. Events were matched as described in Section~4.3 of the main text, and the matched-event counts equal the true-positive counts in Table~4 of the main text. Each entry is the median absolute difference between matched events: $|\Delta t|$ in origin time, $|\Delta lat|$ and $|\Delta lon|$ in relative latitude and longitude, $|\Delta depth|$ in depth, and $|\Delta RMS|$ in HypoDD RMS residual. Latitude and longitude differences are in $10^{-3}$ degrees (approximately 0.11~km per $10^{-3}$ degree of latitude, given the arbitrary reference coordinates).}
\label{tab:matched-event-statistics}
\begin{tabular}{llrrrrrr}
\hline
Test & Picker & \shortstack{Matched\\events} & $|\Delta t|$ (s) & \shortstack{$|\Delta lat|$\\($10^{-3}$ deg)} & \shortstack{$|\Delta lon|$\\($10^{-3}$ deg)} & $|\Delta depth|$ (km) & $|\Delta RMS|$ (s) \\
\hline
Test 1 & PhaseNet & 488 & 0.020 & 0.578 & 0.977 & 0.132 & 0.003 \\
 & PhaseNet TL & 699 & 0.030 & 0.639 & 1.221 & 0.095 & 0.003 \\
 & PhaseNO & 745 & 0.040 & 0.781 & 1.456 & 0.207 & 0.013 \\
 & SWPicker & 488 & 0.070 & 0.952 & 1.473 & 0.240 & 0.003 \\
 & SWPicker TL & 806 & 0.030 & 0.493 & 1.001 & 0.101 & 0.005 \\
\hline
Test 2 & PhaseNet & 1,574 & 0.020 & 0.655 & 0.879 & 0.074 & 0.004 \\
 & PhaseNet TL & 1,781 & 0.020 & 0.655 & 0.871 & 0.077 & 0.002 \\
 & PhaseNO & 1,801 & 0.020 & 0.761 & 0.839 & 0.087 & 0.004 \\
 & SWPicker & 1,315 & 0.050 & 0.875 & 1.530 & 0.152 & 0.002 \\
 & SWPicker TL & 1,783 & 0.030 & 0.757 & 0.855 & 0.075 & 0.006 \\
\hline
Test 3 & PhaseNet & 2,443 & 0.020 & 0.985 & 0.691 & 0.087 & 0.005 \\
 & PhaseNet TL & 3,075 & 0.030 & 0.863 & 0.846 & 0.099 & 0.002 \\
 & PhaseNO & 3,184 & 0.040 & 1.050 & 1.579 & 0.129 & 0.011 \\
 & SWPicker & 1,836 & 0.050 & 0.798 & 0.765 & 0.211 & 0.004 \\
 & SWPicker TL & 3,335 & 0.040 & 0.708 & 0.611 & 0.123 & 0.007 \\
\hline
Test 4 & PhaseNet & 213 & 0.080 & 3.899 & 2.197 & 0.283 & 0.004 \\
 & PhaseNet TL & 491 & 0.080 & 1.672 & 2.515 & 0.227 & 0.006 \\
 & PhaseNO & 522 & 0.080 & 1.636 & 2.955 & 0.227 & 0.019 \\
 & SWPicker & 467 & 0.110 & 2.905 & 3.060 & 0.305 & 0.005 \\
 & SWPicker TL & 615 & 0.090 & 1.961 & 2.328 & 0.210 & 0.001 \\
\hline
\end{tabular}
\end{table*}

\noindent The following Test 1 waveform panels  (Figures~\ref{fig:s-wf-first}--\ref{fig:s-wf-last}) show relocated SWPicker TL event windows alongside corresponding ISTI and PhaseNet TL HypoDD catalog information. Ten of the 76 additional-event candidates (SWPicker TL events not matched one-to-one to an ISTI event) are shown, selected at roughly every seventh event in event-identifier order. In each panel, traces are plotted against hypocentral distance, orange and blue markers indicate P and S arrivals, respectively, and the legend identifies the catalog represented by each line style. The panels are provided for qualitative inspection of candidate events and associated picks and do not represent independent analyst adjudication of every candidate.\par

\clearpage
\begin{figure*}
\centering
\includegraphics[width=\textwidth,height=0.39\textheight,keepaspectratio]{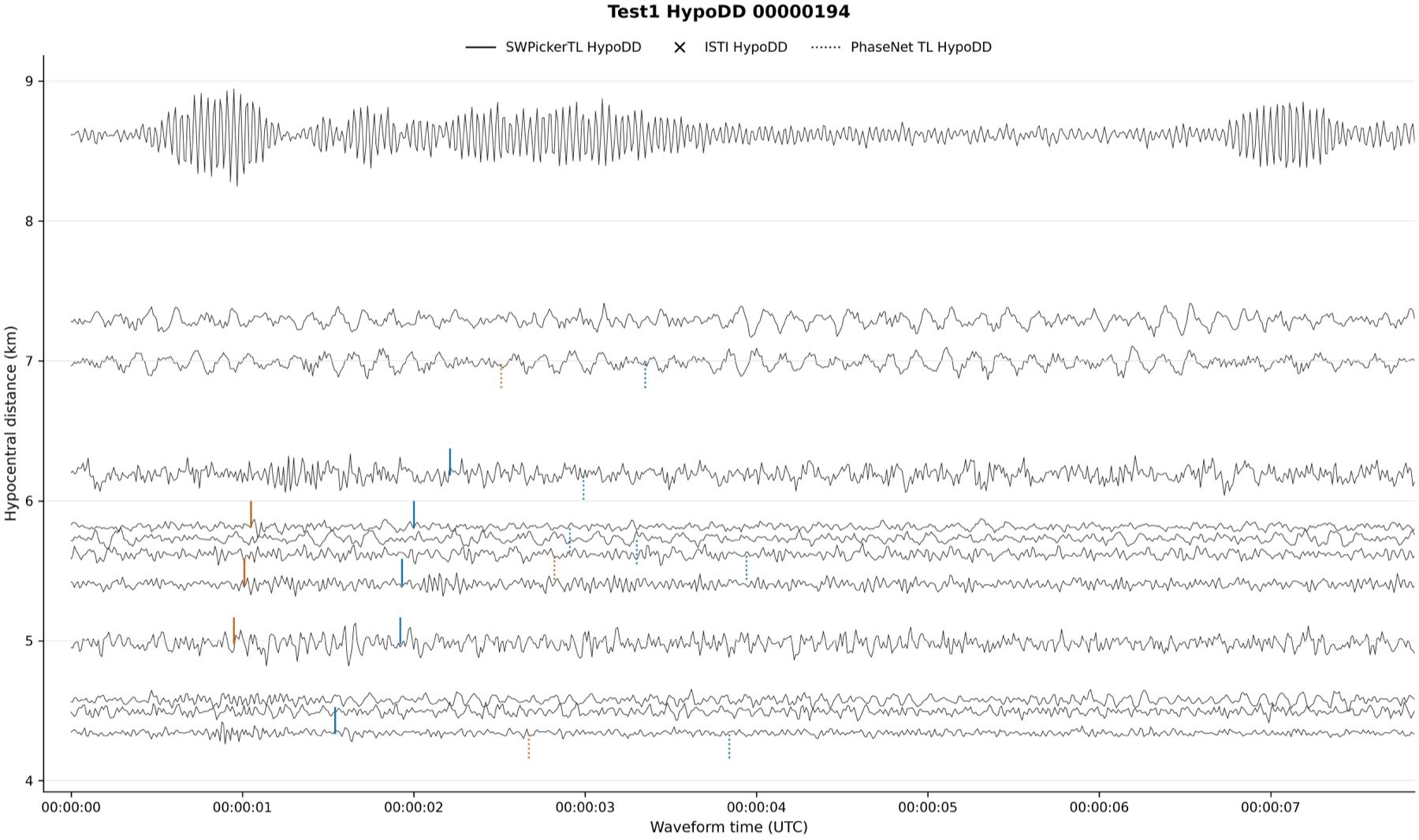}
\caption{Test 1 waveform panel for event 00000194.}
\includegraphics[width=\textwidth,height=0.39\textheight,keepaspectratio]{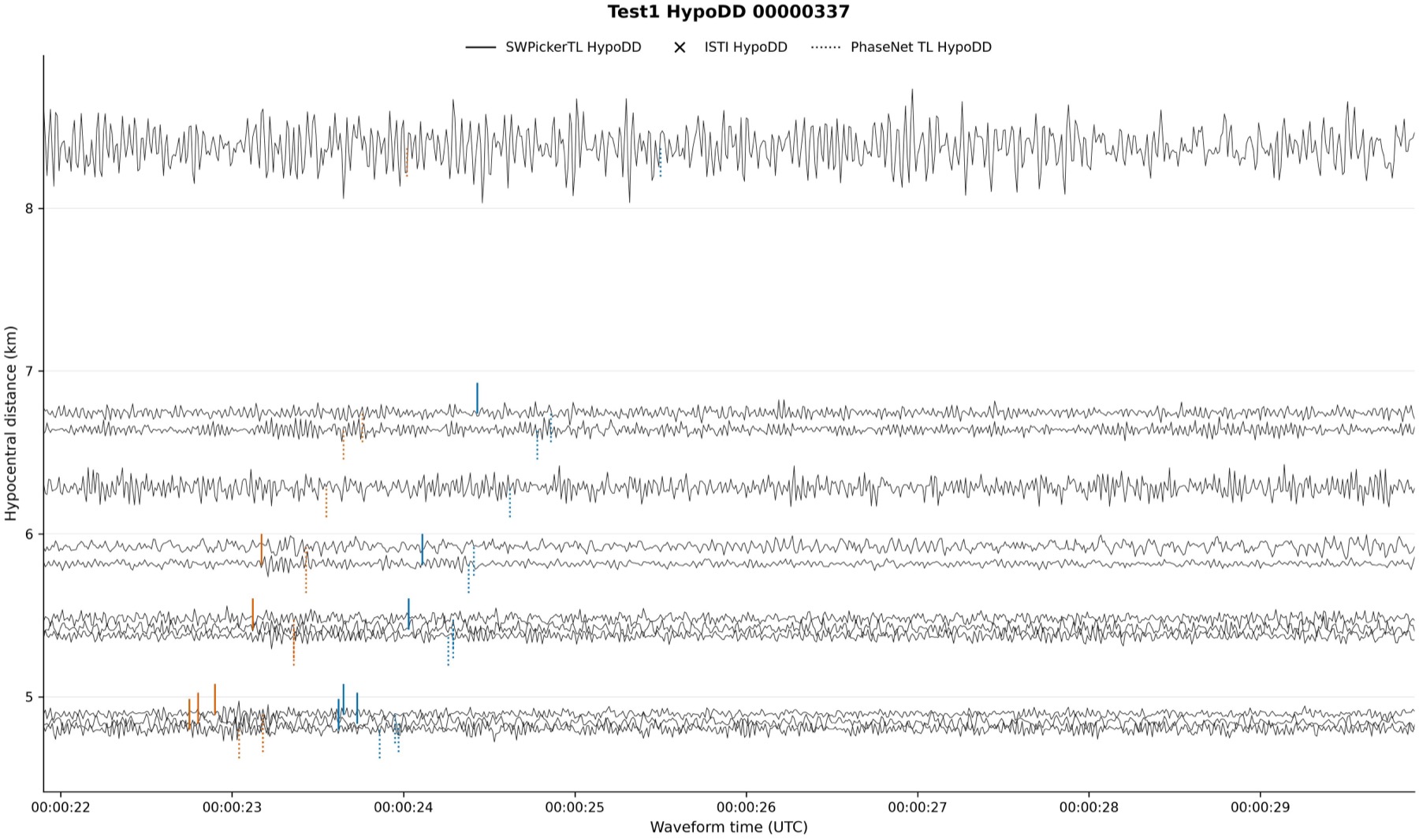}
\caption{Test 1 waveform panel for event 00000337.}
\end{figure*}
\clearpage
\begin{figure*}
\centering
\includegraphics[width=\textwidth,height=0.39\textheight,keepaspectratio]{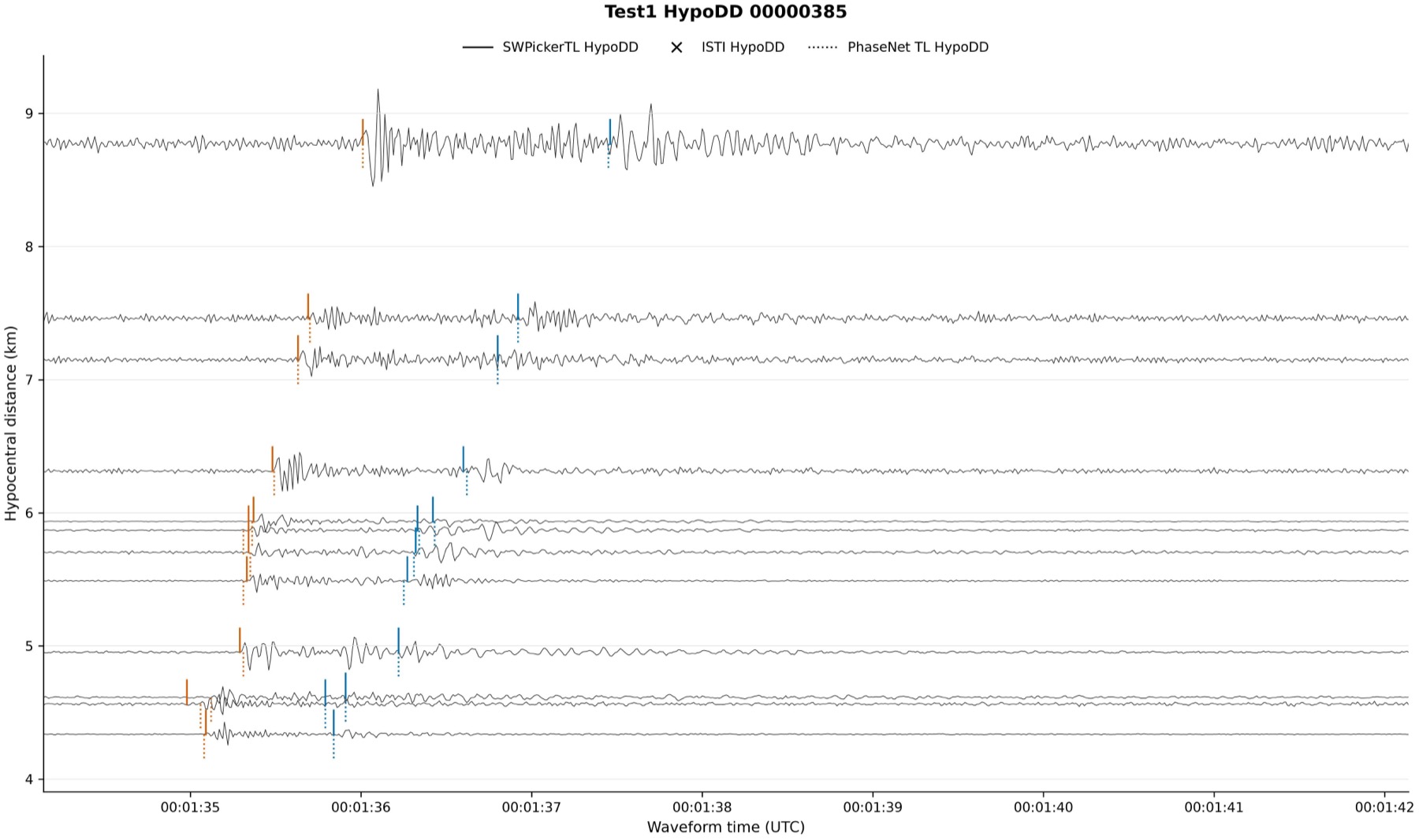}
\caption{Test 1 waveform panel for event 00000385.}
\includegraphics[width=\textwidth,height=0.39\textheight,keepaspectratio]{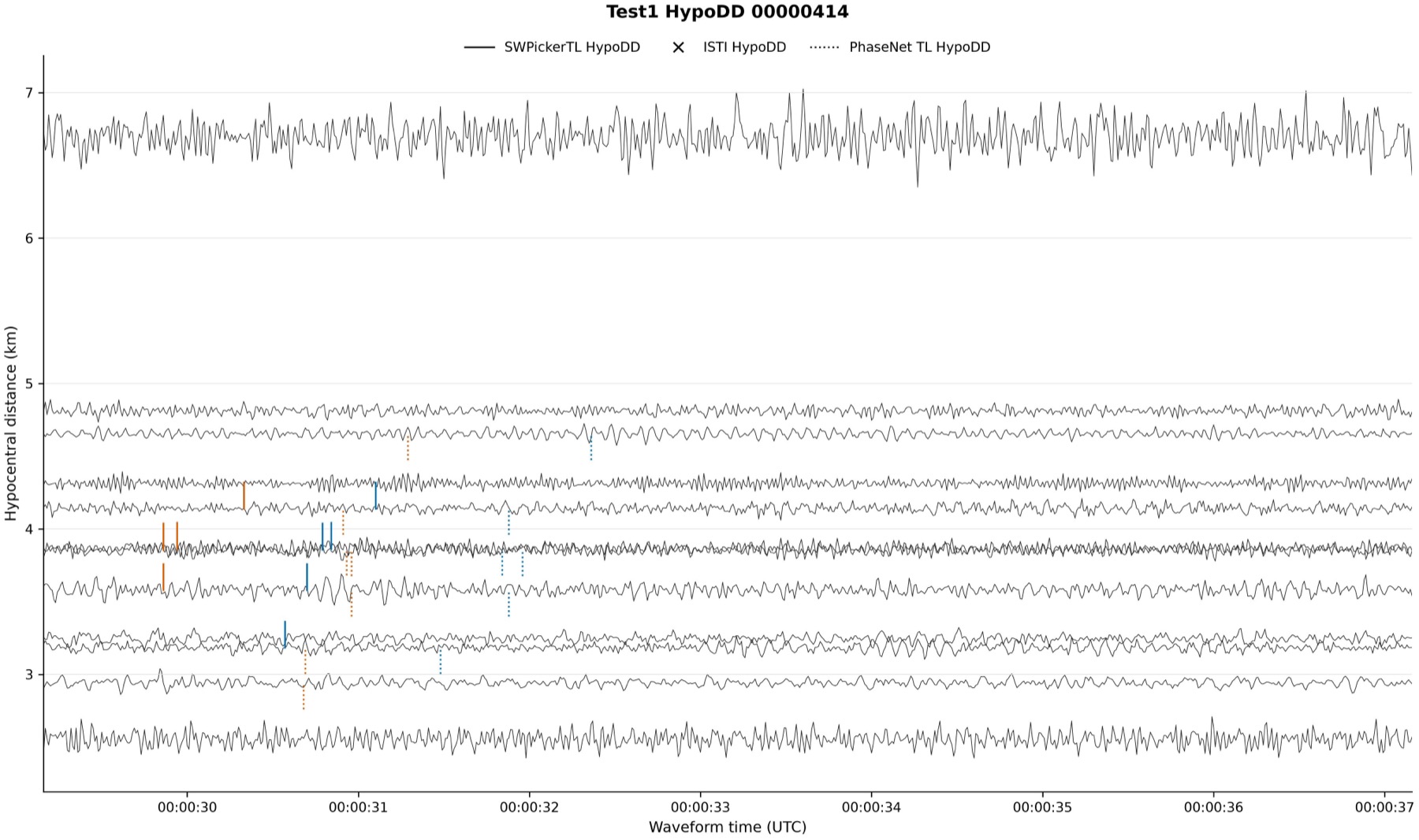}
\caption{Test 1 waveform panel for event 00000414.}
\end{figure*}
\clearpage
\begin{figure*}
\centering
\includegraphics[width=\textwidth,height=0.39\textheight,keepaspectratio]{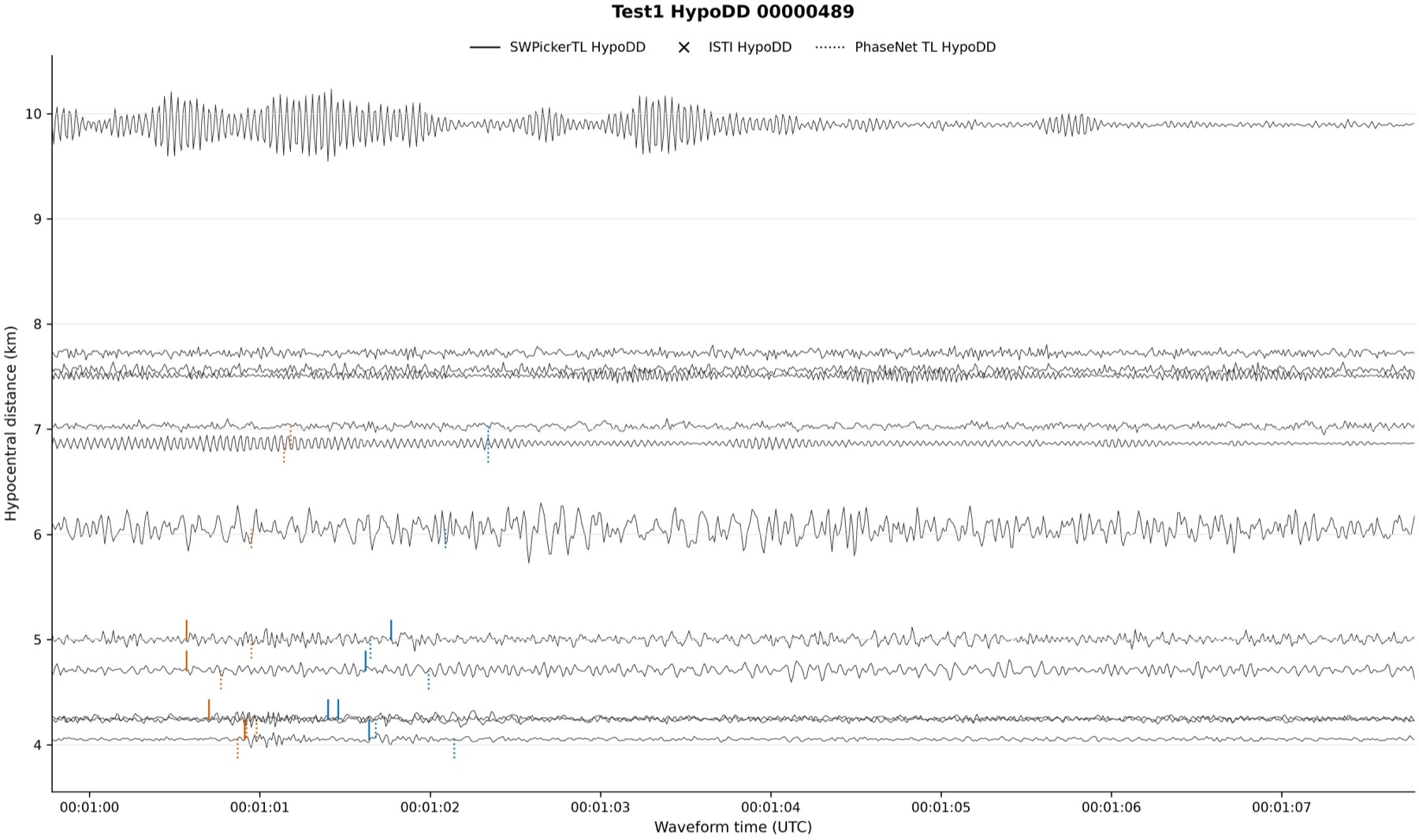}
\caption{Test 1 waveform panel for event 00000489.}
\includegraphics[width=\textwidth,height=0.39\textheight,keepaspectratio]{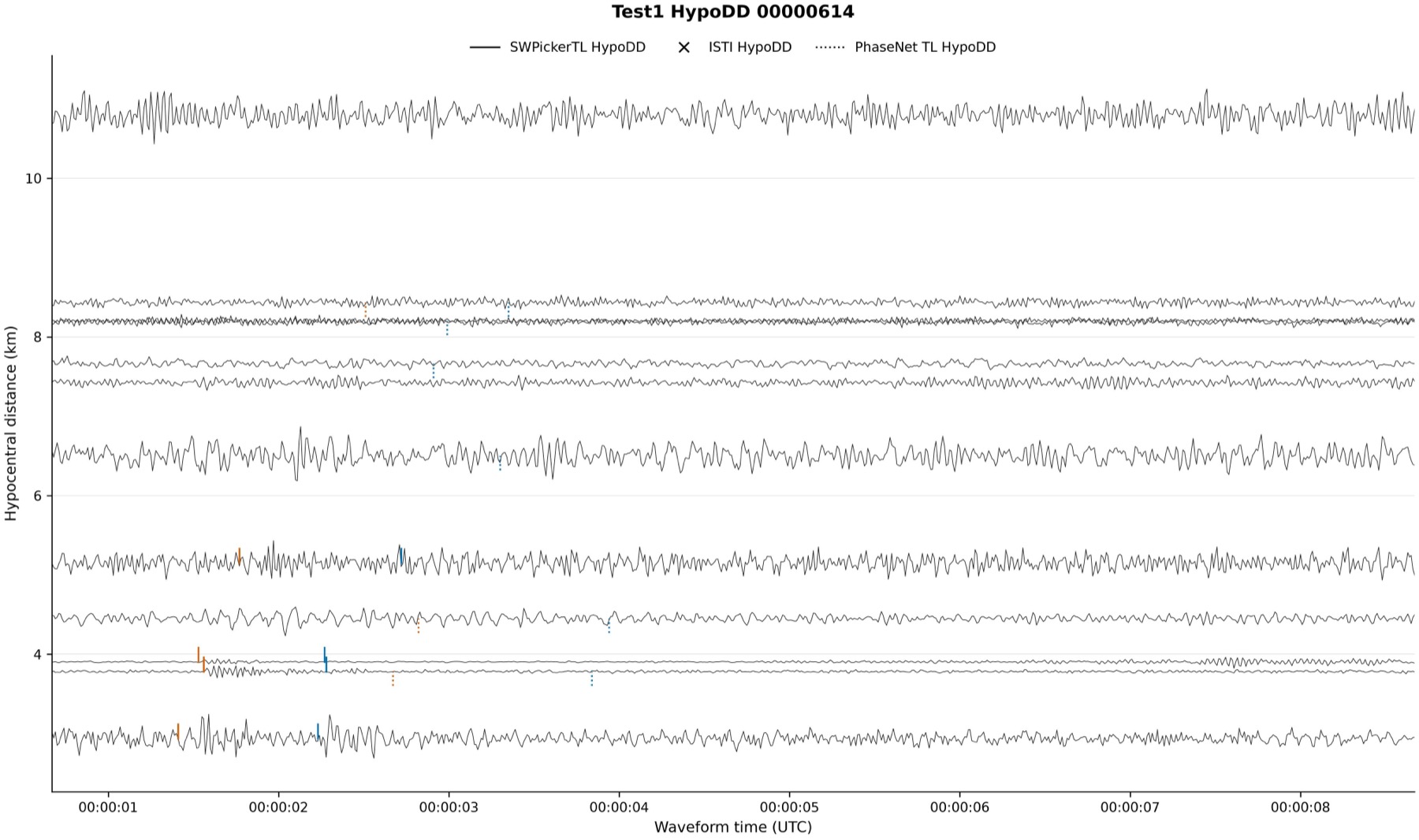}
\caption{Test 1 waveform panel for event 00000614.}
\end{figure*}
\clearpage
\clearpage

\end{document}